\pdfoutput=1
\documentclass{article}
\usepackage[preprint]{neurips_2026}
\usepackage[utf8]{inputenc}
\usepackage{amsmath}
\usepackage{amssymb}
\usepackage{array}
\usepackage{longtable}
\usepackage{graphicx}
\usepackage{tikz}
\usetikzlibrary{positioning,arrows.meta}
\usepackage{hyperref}
\newcommand{\uNoiseLow}{0.1}
\newcommand{\uNoiseMid}{0.4}
\newcommand{\uNoiseHigh}{1.2}
\newcommand{\uSideSmall}{64}
\newcommand{\uSideLarge}{128}
\newcommand{\uOrderedRuns}{16}
\newcommand{\uLogarithmicRuns}{16}
\newcommand{\uHarmonicRatioLow}{1.15}
\newcommand{\uHarmonicRatioMid}{1.26}
\newcommand{\uChordNearestHigh}{1.00}
\newcommand{\uChordExponentialHigh}{0.46}
\newcommand{\uChordSigmaOneHigh}{0.50}
\newcommand{\uChordSigmaThreeHigh}{0.92}
\newcommand{\uScalingSideA}{128}
\newcommand{\uScalingSideB}{512}
\newcommand{\uScalingSideC}{1024}
\newcommand{\uFarExponentialA}{0.531}
\newcommand{\uFarExponentialB}{0.549}
\newcommand{\uFarExponentialC}{0.558}
\newcommand{\uFarSigmaOneA}{0.580}
\newcommand{\uFarSigmaOneB}{0.577}
\newcommand{\uFarSigmaOneC}{0.577}
\newcommand{\uFarSigmaThreeA}{1.198}
\newcommand{\uFarSigmaThreeB}{1.448}
\newcommand{\uFarSigmaThreeC}{1.572}
\newcommand{\uStiffnessRatio}{25}
\newcommand{\uOccTauFast}{5}
\newcommand{\uOccTauSlow}{20}
\newcommand{\uOccRateLow}{0.5}
\newcommand{\uOccRateHigh}{8}
\newcommand{\uOccNextShort}{10}
\newcommand{\uOccNextLong}{30}
\newcommand{\uOccDistanceMin}{2.0}
\newcommand{\uOccDistanceMax}{3.5}
\newcommand{\uOccPassMinPercent}{0.013}
\newcommand{\uOccPassMaxPercent}{2.4}
\newcommand{\uOccCountPassMinPercent}{0.013}
\newcommand{\uOccCountPassMaxPercent}{2.4}
\newcommand{\uOccShiftMax}{3}
\newcommand{\uOccShareMin}{1/16}
\newcommand{\uOccLatchShortMs}{1}
\newcommand{\uOccLatchLongMs}{5}
\newcommand{\uOccResolutionPercent}{10}
\newcommand{\uOccBitOrders}{100}
\newcommand{\uOccContentShortMs}{40}
\newcommand{\uOccContentLongMs}{400}
\newcommand{\uOccCarriersFew}{10}
\newcommand{\uOccCarriersMid}{100}
\newcommand{\uOccCarriersMany}{1000}
\newcommand{\uOccInstantLinkMin}{0.025}
\newcommand{\uOccHitMinLong}{0.085}
\newcommand{\uOccHitMaxLong}{0.997}
\newcommand{\uOccLinkFewLong}{0.59}
\newcommand{\uOccLinkMidShort}{0.59}
\newcommand{\uYardLow}{0.01}
\newcommand{\uYardHigh}{0.6}
\newcommand{\uYardBinaryCeiling}{0.34}
\newcommand{\uYardBestMin}{0.64}
\newcommand{\uYardHitMinHigh}{0.036}
\newcommand{\uCorShareTol}{0.75}
\newcommand{\uCorPaths}{256}
\newcommand{\uCorLinkMidTol}{0.88}
\newcommand{\uCorLinkManyTol}{0.98}
\newcommand{\uCorLinkShortTol}{0.23}
\newcommand{\uCorShareA}{0.25}
\newcommand{\uCorMissA}{0.0018}
\newcommand{\uCorShareB}{0.5}
\newcommand{\uCorMissB}{0.017}
\newcommand{\uCorMissC}{0.12}
\newcommand{\uCorResolutionRho}{0.012}
\newcommand{\uSwClockGHz}{1}
\newcommand{\uSwActivityLow}{0.02}
\newcommand{\uSwActivityHigh}{0.5}
\newcommand{\uSwTransitionPs}{20}
\newcommand{\uSwNodePassMinPercent}{0.02}
\newcommand{\uSwNodePassMaxPercent}{0.5}
\newcommand{\uSwNoTransitionOrders}{100}
\newcommand{\uSwAperturePs}{20}
\newcommand{\uSwTauPs}{10}
\newcommand{\uSwDataMHz}{100}
\newcommand{\uSwSyncPassPercent}{0.2}
\newcommand{\uSwSyncEventsLong}{8\times10^{5}}
\newcommand{\uSwMtbfOrders}{29}
\newcommand{\uWinPerceptMs}{20}
\newcommand{\uWinLongestMs}{1000}
\newcommand{\uWinLowManyMs}{3}
\newcommand{\uWinLowMidMs}{31}
\newcommand{\uWinLinkPercept}{0.98}
\newcommand{\uBrTaskSdLow}{2}
\newcommand{\uBrTaskSdHigh}{10}
\newcommand{\uBrTaskTauShort}{20}
\newcommand{\uBrTaskTauLong}{100}
\newcommand{\uBrAccHigh}{0.75}
\newcommand{\uBrAccLow}{0.7}
\newcommand{\uBrNeuralEffect}{0.2}
\newcommand{\uBrCutoffMin}{17}
\newcommand{\uBrCutoffMax}{95}
\newcommand{\uBrGapMin}{0.025}
\newcommand{\uBrGapMax}{0.06}
\newcommand{\uBrGapOtherMax}{0.075}
\newcommand{\uBrNnCutoffMin}{33}
\newcommand{\uBrNnCutoffMax}{399}
\newcommand{\uBrNnGapPositive}{4}
\newcommand{\uBrNnGapCases}{7}
\newcommand{\uBrNnGapMax}{0.038}
\newcommand{\uBrCommonTeMinPercent}{10}
\newcommand{\uBrCommonTeMaxPercent}{55}
\newcommand{\uBrCommonGapMin}{0.028}
\newcommand{\uBrCommonGapMax}{0.065}
\newcommand{\uBrBlockTrials}{100}
\newcommand{\uBrTrialsBehaviour}{1248}
\newcommand{\uBrTrialsNeural}{393}
\newcommand{\uBrTeTolPercent}{4.4}
\newcommand{\uBrGapTol}{0.006}
\newcommand{\uBrOuVisitMinPercent}{100}
\newcommand{\uBrHeldVisitMaxPercent}{21}
\newcommand{\uBrHeldStimuliFew}{3}
\newcommand{\uBrHeldStimuliMany}{5}
\newcommand{\uBrHeldSpread}{0.5}
\newcommand{\uBrHeldDecodMin}{0.99}
\newcommand{\uBrHeldFloorTeMinPercent}{107}
\newcommand{\uBrHeldFloorTeMaxPercent}{108}
\newcommand{\uBrHeldSettleTaus}{5}
\newcommand{\uBrNoiseMarginPercent}{5}
\newcommand{\uBrHeldNoise}{9.4}
\newcommand{\uBrHeldChannelNoise}{0.53}
\newcommand{\uBrNoiseBlocks}{16}
\newcommand{\uBrHeldNoiseTeMaxPercent}{97}
\newcommand{\uRlSigmaLow}{2}
\newcommand{\uRlSigmaHigh}{4}
\newcommand{\uRlRateLow}{0.5}
\newcommand{\uRlRateHigh}{2}
\newcommand{\uRlTonicPassMinPercent}{0.16}
\newcommand{\uRlTonicPassMaxPercent}{1.5}
\newcommand{\uRlTonicHitMin}{0.28}
\newcommand{\uRlTonicHitMax}{0.84}
\newcommand{\uRlBurstPassMinPercent}{0.3}
\newcommand{\uRlBurstPassMaxPercent}{1.6}
\newcommand{\uRlBurstHitMin}{0.07}
\newcommand{\uRlBurstHitMax}{0.34}
\newcommand{\uRlHitRatioMin}{2.3}
\newcommand{\uRlResolutionPercent}{8.5}
\newcommand{\uRecCellsTotal}{240}
\newcommand{\uRecCellsQuiet}{86}
\newcommand{\uRecCellsWhisk}{73}
\newcommand{\uRecTimedSweeps}{689}
\newcommand{\uRecSlowMs}{100}
\newcommand{\uRecMinStateS}{10}
\newcommand{\uRecSlowAltMs}{200}
\newcommand{\uRecDistanceMed}{3.7}
\newcommand{\uRecDistanceLow}{2.2}
\newcommand{\uRecDistanceHigh}{5.1}
\newcommand{\uRecFastMsLow}{11}
\newcommand{\uRecFastMsHigh}{17}
\newcommand{\uRecPassMedPercent}{0.15}
\newcommand{\uRecPassLowPercent}{0.025}
\newcommand{\uRecPassHighPercent}{1.3}
\newcommand{\uRecPassInsidePercent}{90}
\newcommand{\uRecHitMedLong}{0.15}
\newcommand{\uRecHitLowLong}{0.01}
\newcommand{\uRecHitHighLong}{0.51}
\newcommand{\uRecHitBelowPercent}{31}
\newcommand{\uRecLinkFewLong}{0.91}
\newcommand{\uRecHitMedLongWhisk}{0.13}
\newcommand{\uRecDistanceMedWhisk}{4.1}
\newcommand{\uRecHitMedLongAlt}{0.13}
\newcommand{\uRecPassMedPercentAlt}{0.12}
\newcommand{\uRecRateRatioMed}{0.47}
\newcommand{\uRecRateWithinTwoPercent}{48}

\newcommand{\ueFibreCm}{15}
\newcommand{\ueVelocitySlow}{4.9}
\newcommand{\ueVelocityFast}{8.8}
\newcommand{\ueSynapseMs}{0.5}
\newcommand{\ueContentMs}{400}
\newcommand{\ueReduction}{10}
\newcommand{\ueConeSlowMs}{31}
\newcommand{\ueConeFastMs}{18}
\newcommand{\ueVelocityMax}{20}
\newcommand{\ueConeMaxMs}{8}
\newcommand{\ueFieldPeak}{2.4}
\newcommand{\ueFieldDetection}{0.14}
\newcommand{\ueFieldReachMm}{3.8}
\newcommand{\ueFieldDeficitOrders}{5}
\newcommand{\ueTauSlowMs}{160}
\newcommand{\ueLocalCm}{5}
\newcommand{\ueConeLocalMaxMs}{3}
\newcommand{\ueConeLocalFastMs}{6.2}
\newcommand{\ueTauLocalMs}{171}
\newcommand{\ueFieldDeficitLocalOrders}{3.5}
\newcommand{\ueTauFastMs}{166}
\newcommand{\ueMarginPercent}{41}
\newcommand{\ueSupplyPercent}{10}
\newcommand{\ueNoiseToMargin}{0.24}
\newcommand{\ueFluctuationTV}{0.38}
\newcommand{\ueNodeCapFf}{1}
\newcommand{\ueThermalNoiseMv}{2}
\newcommand{\ueMarginToNoise}{506}
\newcommand{\ueErrorOrders}{100}
\newcommand{\ueGradedWindowPercent}{0.099}
\newcommand{\ueEpspMv}{1.3}
\newcommand{\ueEpspCv}{0.52}
\newcommand{\ueMembraneNoiseMv}{0.54}
\newcommand{\ueCorticalShiftToJitter}{1.5}
\newcommand{\ueCorticalTV}{0.55}
\newcommand{\ueEpspPassMv}{0.64}
\newcommand{\ueVmCorrelationQuiet}{0.72}
\newcommand{\ueVmCorrelationWhisk}{0.33}
\newcommand{\uePreSpikeMv}{9}
\newcommand{\ueNeighbourPreSpikeMv}{1.4}
\newcommand{\ueEdgeQuantile}{0.3}
\newcommand{\ueMatchedNoiseToStep}{0.24}
\newcommand{\ueNoiseMatchMaxStep}{4.1}
\newcommand{\ueNoiseMatchFailPercent}{52}
\newcommand{\ueBridgeStepToNoise}{10}
\newcommand{\ueBandMatchFailPercent}{74}
\newcommand{\ueBridgeMinCutoffHz}{1}

\renewcommand{\cite}[1]{\citep{#1}}
\makeatletter
\AtBeginDocument{\let\NATlink@start\hyper@natlinkstart\let\NATlink@end\hyper@natlinkend\def\hyper@natlinkstart#1{\leavevmode\hbox\bgroup\NATlink@start{#1}}\def\hyper@natlinkend{\NATlink@end\egroup}}
\makeatother
\newcommand{\claim}[2]{\item #2 (Section~\ref{#1}).}

\title{Unity requires physically enforced agreement}
\author{Sebastian Bobadilla-Suarez\\
Independent Researcher\\
\texttt{sebastian.bobadilla.s@gmail.com}\\
ORCID: \href{https://orcid.org/0000-0002-5951-0772}{0000-0002-5951-0772}}

\begin{document}
\maketitle

\begin{abstract}
A conscious scene is experienced as one scene, although many brain regions
contribute to it. We propose that this unity requires physically enforced
agreement: the regions must be coupled so that any change in one, as long as it
exceeds that region's own noise, reaches the others and pulls them back toward
agreement within the time a percept takes to form. The condition is stricter
than cause and effect, since the bits of a computer also act on one another,
and it separates cortex from digital hardware at a finer functional grain than
the algorithm. A machine-checked bound makes the digital side precise: under
noise, content read from bits responds to a small physical change by at most
the probability that a bit comes near its threshold, so bits read well clear of
their thresholds fail the condition. Applied to model membranes fitted to
recordings from awake mice, the same test finds that at least one of
\uOccCarriersFew{} independent carriers reaches a sensitive state within a
percept's time with probability at least \uRecLinkFewLong{}. The premise itself
is an empirical hypothesis, and we propose an experiment to test it: reconnect
two cortical regions through an analog or a quantized loop, vary bandwidth and
quantization separately, and compare reports of unity with a rival model in
which only bandwidth, delay and nonlinearity matter. The condition also
predicts that cortical coupling restores agreement within \ueTauFastMs{}~ms.
\end{abstract}

\section{Introduction}
\label{sec:intro}

When you watch a bird fly across the sky, you see one bird in one scene. Yet
many parts of your brain work on that scene at once. A visual area tracks where
the bird is, and a parietal area tracks the same location to plan a reach
toward it. Each part describes a piece of the same situation, and their
descriptions agree. This paper asks what kind of agreement that has to be.

Parts can agree in two ways. Picture first a set of weights joined by springs.
Each weight's position is a graded physical quantity that pulls on its
neighbours all the time, so no weight can move, even slightly, without dragging
the others after it. The weights are coordinates of one physical state, and above
their own noise they cannot vary independently at any scale. We call this
agreement \emph{physically enforced}. Picture next a set of account books kept
consistent by a clerk, who at fixed times compares the books and corrects any
mismatch. Between checks a smudge on one page changes nothing in any other book.
The books agree only because a rule makes them agree, and we call this
agreement \emph{computed}. The springs make one system in the sense physics
uses; the books are many systems kept in step by a protocol. Both involve
causes, of course: the clerk reads one book and writes in another. The
difference is which changes get through. Any displacement of a weight changes
the pull on its neighbours, whereas a smudge that leaves a numeral readable
changes nothing the clerk does.

A digital chip is of the second kind. Each bit is a separate record, built to
ignore small disturbances: a voltage a little above or below the level for 1
still reads as 1. That makes computers reliable, and it also seals each bit off
from small changes in every other bit, so whatever agreement a program produces
among its bits is computed. The line falls where the bits are read: a converter
that samples a graded signal finer than its noise is judged by the same test,
and can pass it. Our premise is that
the unity of an experience is agreement of the first kind.

\paragraph{Premise P (physical unity).} A system's contents are unified only if,
for every two regions whose contents overlap and in every window of the
contents' own time scale, some content-bearing carrier of each region responds
gradedly, above noise, to a carrier of the other, and the coupling between them
shrinks their disagreement within that window. Different carriers and moments
may serve the two directions and different overlaps.

In short, the regions that contribute to one experience must be held together
by a physical coupling that feels small changes above noise and pulls
disagreements back, and not by an exchange of symbols. P is proposed as a
necessary condition for unity. It concerns how conscious contents are held
together; which contents are conscious, and what they are like, lie outside
it. It says nothing
about where in the brain unified contents live: it constrains whichever regions
carry them, whether they span the cortex or are confined to a posterior zone of
it \citep{koch2016}.

\paragraph{A finer grain of function.} P is still a functional condition: it
picks out unity by what physical parts do to one another. What sets it apart is
the level of detail, or \emph{grain}, at which it describes them. Functionalism
leaves the grain open. Described coarsely enough, a nation whose citizens
exchange messages by radio could run a brain's program \citep{block1978}, while
the biology of cognition has been argued to tie mental states to a finer grain
\citep{godfreysmith2016}. Grain includes time: a radio nation standing in for a
brain would run the right program at the wrong pace, still settling where the
bird was after it had flown, and P's content window excludes it on that ground
alone. P sits at the grain of graded physical dynamics, and
computational functionalism about unity at the grain of the algorithm.
Arguments that consciousness depends on embodiment, biology or the substrate
often leave open which physical property does the work. P names one and states
it as a mechanism: what a system's own readers take in, through what margin,
against what noise and within what window. The closest precedent argues that, if
physical dynamics matters to consciousness, processors designed to suppress
deviations from their computational dynamics cannot be conscious
\citep{kleiner2024}. P supplies the scale at which suppression counts, the
parts' own noise, adds that the coupling must restore agreement, and puts both
to a test in cortex. A substrate requirement then becomes
something to measure, by one protocol in cortex and in chips, and to test
against a specified rival model. For cortex the two grains agree. They come apart for a digital simulation of
cortex: it can reproduce the course in which the contents agree, while every
bit inside it stays well clear of its threshold, so that small physical changes
to one bit reach no other. The experiment of Section~\ref{sec:tests} asks which
grain unity tracks. It reconnects two brain regions through a graded or a
digital link, varies bandwidth and quantization separately, and tests an
explicit model in which only bandwidth, delay and nonlinearity matter.

\paragraph{The argument.} The case for P has three parts, defended in
Section~\ref{sec:enforcement}.
\begin{itemize}
\item \emph{Wholeness}, an account of unity: unified experiences are parts of one
total experience. A physical account should therefore say what physically makes
them belong together.
\item \emph{Counting}, our hypothesis about what does: regions belong to one
physical whole when chains of mutual responses above noise join the carriers of
their contents. For a direct link, every change of a carrier between its noise
and its threshold must reach the other.
\item \emph{Restoration}: the coupling pulls overlapping contents back into
agreement before those contents change.
\end{itemize}
Counting says what the physical whole is; restoration says which couplings keep
its contents consistent. Together they motivate P. The formal results then show
what follows: noise margins cap how much a record can respond, records drop out
of the chains that counting builds, and graded readers can join regions.
Whether experience tracks this condition is argued in
Section~\ref{sec:enforcement}, and tested in Section~\ref{sec:tests} through a
stated link between experience and reports.

\paragraph{Noise and time.} Two refinements make P applicable to noisy carriers. Physical
systems are noisy, so P is read on probabilities: a change counts only if it is
larger than the part's own noise, and it must then move what the part does next
by at least as much as the part fluctuates by itself. And a neuron is sensitive
to small inputs mainly when it is close to firing, so asking every neuron to be
sensitive at every instant would count no network of spiking cells as one system.
P asks instead that \emph{some} carrier of each region register the other
regions within each window of the content's time scale.

The paper makes three claims:
\begin{enumerate}
\claim{sec:tests}{P predicts that a bridge which restores unified experience between two cortical regions supplies graded coupling and restores agreement within the content's window; a bridge certified to lack that coupling which still preserves a calibrated readout of unity challenges P and its readout assumption together. A specified dynamical model tests whether bandwidth, delay and quantization explain the readout instead}
\claim{sec:enforcement}{Under a noisy margin, a small physical change moves the next content's distribution by at most the probability of coming near a threshold, a bound that is attained. Digital readouts held within their margins fail the response test, while membrane models, including fits to recordings from awake mice, reach sensitive states within a percept's time scale}
\claim{sec:reach}{Enforced agreement must arrive before the content changes, so P predicts that cortical coupling relaxes within \ueTauFastMs{}~ms across the cortex; on a noisy sheet of coupled oscillators, the coupling's reach decides how far agreement in phase holds}
\end{enumerate}

The formal results listed in Appendix~\ref{app:formal} are machine-checked in
Lean~4. The link to experience is carried by the realization hypothesis and the
readout assumption, and the tests are designed to put both at risk.

\section{Unity as agreement between overlapping regions}
\label{sec:cover}

Think of an atlas. Each page maps one patch of ground, neighbouring pages
overlap, and where they overlap they show the same roads. Pages that agree on
every overlap fit together into one map of the whole territory. We treat the
brain's regions the same way. Each describes part of a shared situation, and
we propose that unity, on the side of content, is this agreement: local
descriptions that match wherever they overlap. When they match, they fix a
single description of the whole.

Synchrony is not unity: two regions can oscillate in phase while encoding a
stimulus at two different locations. Unity is about what overlapping regions
describe, and synchrony is at most one route to it.

\paragraph{Carriers and traces.} A region's \emph{content} is a variable the
system itself reads, not merely one an outside observer can decode: the regions
it drives respond to it, and it determines the quantity the region represents,
such as a location. A variable that meets both conditions is a \emph{carrier};
one that only an observer can decode is a \emph{trace}. The supply current of a
digital circuit reveals enough about its logical state to recover a secret key
\citep{kocher1999}, yet no gate reads it, so it is a trace. In cortex, membrane
potentials and spike times are carriers, because the cells they drive integrate
them. The same test says \emph{when} a variable is a carrier: at the moments its
readers take it in. Feed-forward inhibition
confines a pyramidal cell's integration of its inputs to a window of a few
milliseconds \citep{pouille2001,gabernet2005}, short against the interval
between the spikes it receives \citep{konig1996}, and the timing of first spikes
in somatosensory cortex carries information about a stimulus that the spike
count does not \citep{panzeri2001}. A clocked latch, by contrast, looks at its
input only during a short aperture at the clock edge. The input's value there is
a carrier. The course of the voltage between edges, which nothing reads, is a
trace, like the supply current. So a carrier's \emph{next content} is what its
readers take from it next, at the time they take it: for a membrane, the time of
its next spike; for a node that feeds a latch, its value at the next clock edge.

Agreement is measured between regions whose contents represent a shared
variable. The regions, and each one's content variable, are fixed by this causal
role and by decodability before any agreement is measured. Nobody can make the
measurement trivial by choosing the regions after the fact.

\paragraph{A running example.} A visual area represents the bird's location on
a retinotopic map, and a parietal area represents the same location to plan a
reach. Each area's content is its estimate of the location, carried by the
membrane potentials and spike times of the cells that encode it. Compatible
content, here, is the two estimates agreeing.

\paragraph{The definition, stated precisely.} Region $i$ carries a content
$s_i$, a description of the variables it represents, and regions $i$ and $j$
overlap in the variables both represent. Restricting a content to an overlap
keeps only the shared variables. The contents are \emph{compatible} when every
two agree on their overlap, $s_i|_{i\cap j}=s_j|_{i\cap j}$. Compatible contents
extend to exactly one global description whose restriction to each region is
that region's content. Compatibility is our proposed correlate of unity, and
the \emph{overlap discrepancy} measures how far contents fall short of it: the
largest distance between two contents restricted to a common overlap.

Approximate agreement still fixes one description: if every overlap discrepancy
of real-valued contents is at most $\varepsilon$, a weighted average of the
contents that cover each variable is within $\varepsilon$ of every region's
content. Agreement is measured by decoding, and two accurate decoders agree
whatever produced their agreement, since $|d_A-d_B|\le|e_A|+|e_B|$ for errors
$e_A$ and $e_B$. The measure is therefore the agreement \emph{in excess of} what
the two errors imply. These results are proved in a companion paper
\citep{bobadillasuarez2026coherence}, and P adds a condition on how that
agreement is produced.

\paragraph{Two stages.} The companion paper tests whether excess decoded
agreement tracks unified content. The bridge of Section~\ref{sec:tests} then
tests how that agreement is physically produced. Moving from either to
experience needs a readout checked against reports of unity while visibility,
attention and task performance are varied (Section~\ref{sec:tests}). If decoded
agreement fails the companion's test, the experiential test falls back on that
report readout. In animals, behaviour tests integration across regions and the
mechanism behind it.

\section{Enforced agreement and computed agreement}
\label{sec:enforcement}

\paragraph{The argument in outline.} Five definitions make ``physically
enforced'' precise. Two theorems then show that content read from bits barely
responds to small changes, first without noise and then with it. Next comes the
case for the premise: wholeness asks for a physical realization, counting says
what that realization is, and restoration adds a deadline. Finally, one
measurement protocol, applied to a cortical membrane and to a logic node, shows
where each substrate's carriers pass.

\paragraph{Definitions.} Each is stated in words first.
\begin{itemize}
\item \emph{Micro state and content.} A system has a physical state, its
\emph{micro state} $x=(x_i)_i$, made up of the states $x_i$ of its regions. One
step of its physics carries $x$ to $f(x)$. A \emph{content map} $\pi$ reads each
region's content off the micro state. The content level is \emph{closed} when
the next content can be computed from the current content alone, without
looking at the micro state: $\pi\circ f = g\circ\pi$ for some content dynamics
$g$. A digital computer's logical level is closed by design. The next content
$\pi(f(x))$ of a carrier is what its readers take from it next.
\item \emph{Noise margin.} A readout has a noise margin on a set of states when
each state in it has a neighbourhood on which the readout is constant, as any
voltage well above a bit's threshold reads as 1.
\item \emph{Graded dependence.} Content depends gradedly on a region when
arbitrarily small changes to that region can move the next content. Formally, no
neighbourhood of the region's micro state leaves the next content unchanged
while the other regions are held fixed.
\item \emph{Contraction.} The overlap discrepancy \emph{contracts} near a state
when one step of $f$ shrinks it by a factor below one throughout a
neighbourhood of that state, so perturbations too small to cross any threshold
are pulled back toward agreement along with larger ones.
\item \emph{Physical enforcement.} Agreement is physically enforced at a state
when content depends gradedly on each overlapping region there and the
overlap discrepancy contracts nearby. These are two separate requirements:
feeling small changes, and pulling disagreement back. P applies them carrier
by carrier and window by window: in each content window some carrier reaches
across each overlap in each direction, and the coupling restores agreement
within the window.
\end{itemize}

\paragraph{The margin lemma.} In words: content read through a margin cannot
feel small enough physical changes. Precisely, if the micro dynamics is
continuous and carries a state into a margin's operating set, the next content
depends gradedly on no region's micro state. The proof takes one line:
continuity carries a small enough neighbourhood of each region's micro state
into the neighbourhood on which the readout is constant. A finite word of
thresholded quantities has a margin away from its thresholds, so the lemma
covers contents read from bits away from their thresholds. The lemma is
mathematics; why it should matter for unity is argued below.

\paragraph{Noise.} A noisy threshold's chance of flipping can vary smoothly with
its input voltage even inside a nominal margin. Its next-content probability
can therefore retain a small physical dependence that the exact margin lemma
discards. P is read on response probabilities relative to the source's noise.

The \emph{response} of a content to a region at scale $\eta$ is the largest
change that moving the region by at most $\eta$ makes to the probability of any
outcome of the next content, a total-variation distance. The yardstick for a
large response is the response that a shift of one standard deviation produces
in a Gaussian carrier,
$2\Phi(1/2)-1=\ueFluctuationTV$, and call it \emph{the fluctuation}: a response
this large moves the content by as much as the content naturally fluctuates.
Graded dependence above the noise floor asks the response to reach the
fluctuation for every change of the region that is larger than its own noise and
smaller than the change that crosses one of its thresholds. When the region
moves a carrier linearly under additive noise whose density has a single peak,
Gaussian or heavy-tailed, a larger change moves the content at least as much as
a smaller one, and the criterion is met exactly when a change of one noise
amplitude reaches the fluctuation (Appendix~\ref{app:noise} treats noise whose
law changes with the state). No constant is fitted to either substrate.

\paragraph{The noisy margin theorem.} The margin lemma has a noisy form, and it
is this form that carries the argument. Let each realization of the noise fix an
$L$-Lipschitz step of the micro dynamics, one that stretches no distance by more
than a factor $L$. Let the content be constant within radius $r$ of the noisy
successor, except on a set of realizations of probability at most
$\varepsilon$. Then a change of one region smaller than $r/L$ moves the
probability of every outcome of the next content by at most $\varepsilon$. For
anything computed from bits, $\varepsilon$ is the probability that some bit of
the noisy successor lands within $\delta$ of its threshold, and the bound is
attained. We call $\varepsilon$ the \emph{margin exception probability}. It
counts every near approach to a threshold, including those that still produce
the right bit, so it can exceed the chip's error rate and has to be checked on
its own. A readout fails the response criterion when two things hold:
$\varepsilon$ is below the fluctuation, and some change larger than the
source's noise still fits inside $r/L$. That change is then a witness, big
enough to count and too small to matter.

\paragraph{The simulation objection.} A digital consensus algorithm can pull
disagreement between contents back, and a simulation can follow a field's
course more precisely than biological noise over any window we observe. The
course of the contents alone therefore leaves the two unseparated. P looks one
level down, at the physical carriers of those contents: the bits inside a
simulation, held within their margins, fail the response test even while the
simulated contents agree. Which carriers are tested, and how, is therefore part
of the argument. Nudging a graded input to the simulation and nudging the
voltage of one of its internal bits are different tests, as the replacement
analysis below shows.

\paragraph{Wholeness and its realization.} On the wholeness view, experiences
are unified when they are parts of a single total experience \citep{bayne2010}.
Their belonging together is a relation among the contents, not one more item
represented alongside them. A physical account of that relation has to say
which carriers take part, how they act on one another, and over what time they
form a whole. Counting answers that the carriers are sensitive to one another.
The motivation is the springs of the introduction. When several regions
describe the same graded variable, a coupling can hold their descriptions
together through every variation physics can tell apart: move one, and the
others respond, while a restoring pull keeps the shared variable consistent.

\paragraph{Why this criterion and not another.} Each part of P can be seen at
work by adding the parts one at a time and asking what each rules out. Plain
causal dependence lets in almost everything: a one-way relay, a common
broadcast, a clerk who reconciles the books once a day, and a digital circuit,
since changing an input bit changes what its readers compute. Asking that the
dependence run both ways and arrive within the content's own window rules out
the relay, the broadcast and the slow clerk: an influence that runs one way, or
lands after the content has changed, enforces nothing about that content. The
window is set by how long the content lasts, so it bites hardest when the world
sets the pace. A nation of citizens relaying a brain's signals by radio
\citep{block1978} could run the right program, but put in a brain's place, with
a human reaction time at every relay, it would still be computing where the
bird was long after the bird had gone. Asking the coupling to contract
disagreement rules out circuits that amplify it. What survives is fast,
reciprocal, restoring dependence, and a digital consensus algorithm on a chip
has all three, since its logic settles in nanoseconds. Only the last
requirement, sensitivity across the whole range between noise and threshold,
separates it from cortex. The margin condition therefore does one job, and its
hardest test is a fast, accurate digital replacement
(Appendix~\ref{app:replacement}).

\paragraph{Counting: one whole, measured at the noise floor.} Two carriers are
\emph{directly coupled} when every admissible change of either, larger than its
own noise and smaller than its threshold, moves the other's next content by at
least the fluctuation. Changes are applied to the coordinates that carry
content, in both directions where both are possible, and a carrier must admit
at least one such change for the test to apply. A \emph{constitutive component}
is a set of carriers joined by chains of direct couplings.

Three things recommend this criterion. First, it intervenes on a variable the
system itself reads, so the verdict belongs to the system and survives a change
of the observer's decoder. Second, the noise and the threshold mark out the
range over which a carrier can vary without changing category, and we propose
that graded contents hold one another in place when each responds to the other
across that whole range. Third, chains let an intermediate graded reader join
two regions, and the window ties the relation to how long a content lasts. The
criterion's strength is that one intervention protocol applies to every
substrate. Its commitment about experience is that unity requires this kind of
constraint even when a coarser causal organization produces the same reports.

\paragraph{Records in the coupling graph.} A \emph{record} is a content held by
a margin. Records still take part in ordinary cause and effect, through changes
of their symbols. Under the noisy-margin hypotheses above, counting treats them
in three ways.
\begin{itemize}
\item A region whose content is held by a margin, with an exception probability
below the fluctuation, is coupled to no region that admits a change above its
noise inside the margin, whatever the regions it reads carry. It shares a
component only with itself.
\item For any set of such records, two regions share a component exactly when
a chain of couplings avoiding every record joins them. A rule that reads
records and writes records adds more isolated vertices, not links.
\item When a region's next content depends on another only through such a
record's symbol, a change inside the margin moves it by at most the record's
exception probability. Writing a correction back through that symbol keeps the
same bound.
\end{itemize}

\paragraph{Graded readers join.} A region whose content moves with two regions
above their noise, and moves them in turn, joins their components even when
they share no direct coupling. Under linear dynamics with uniform noise such a
reader joins two regions that a record reading the same two leaves apart
(Appendix~\ref{app:formal}). A register holding the bird's location as a number
is a record; a cell that integrates spike times from the visual and parietal
areas and projects back to both is a candidate graded reader. It joins them
when the measured responses meet the criterion in each direction. A workspace
built from reliable records can still make contents jointly accessible; on P,
whether they form one physical whole is settled by the coupling graph and the
restoring dynamics.

\paragraph{A precedent: clusters in a gas.} Physics already counts systems by
comparing an interaction with the parts' own fluctuations. In the theory of
imperfect gases, two molecules belong to one physical cluster when their
attraction outweighs the kinetic energy of their relative thermal motion, and a
cluster is a set of molecules joined by chains of such bonds
\citep{hill1955,sator2003}. Molecules whose attraction is weaker than their
thermal motion still interact, and that interaction changes the pressure of the
gas, yet it joins them into no cluster. The precedent is the method: compare a
coupling with the parts' own fluctuations, and join parts through chains. The
gas criterion counts bound clusters of molecules; counting applies the same
method to carriers of content, and its bearing on experience rests on the
argument above.

\paragraph{From coupling to P.} When overlap is symmetric, graded dependence
across every overlap in both directions is equivalent to \emph{direct mutual
coupling} across every overlap. Membership in one component then follows
through chains, though a chain can join two regions that have no direct link.
For regions with many carriers, the condition asks only that some carrier reach
each overlapping region, in each direction, within every content window. The
two directions may use different carriers and moments, which is weaker than
asking every carrier to pass, as a formal example shows. P then adds that the
coupling must shrink disagreement in time. The connectivity result covers the
sensitivity half, and restoration is tested separately.

\paragraph{The chip, counted.} A logic node of \ueNodeCapFf{}~fF at room
temperature has thermal noise of \ueThermalNoiseMv{}~mV
\citep{johnson1928,nyquist1928}, and the textbook inverter's margin is
\ueMarginToNoise{} times that. A change of one noise amplitude flips the bit with
probability below $10^{-\ueErrorOrders}$ \citep{kish2002}. With margins maintained
at the readouts, the response test isolates each bit in the constitutive graph.
The bits still act on one another through their logical updates, which run on
the chip's interacting voltages; what they lack is a response to small changes
in one another (Appendix~\ref{app:count}).

\paragraph{Where the line falls.} The same test is applied inside each
substrate. A membrane's spike time can respond gradedly near threshold, while a
count read through a maintained margin is a record. The membrane calculations
below find how often a membrane is in a sensitive state, and an analog
crossbar's column currents are another candidate carrier. Whether any of these
contributes to P also depends on what downstream cells or arrays read, and on
whether the shared content is restored (Section~\ref{sec:ai}).

\paragraph{The membrane, counted.} A spike time passes the test at the moment
the membrane rises through threshold, where one unitary cortical input shifts
the spike by \ueCorticalShiftToJitter{} times its jitter
(Appendix~\ref{app:noise}). To see how often a membrane is in such a state, the
protocol applied to the logic node is applied to a leaky integrate-and-fire
membrane driven by white noise, over every state it occupies, with time
constants of \uOccTauFast{} to \uOccTauSlow{}~ms
\citep{destexhe1999,destexhe2003} and rates of \uOccRateLow{} to
\uOccRateHigh{}~Hz \citep{hromadka2008}. It sits on average \uOccDistanceMin{} to
\uOccDistanceMax{} noise amplitudes below threshold and passes at
\uOccPassMinPercent{} to \uOccPassMaxPercent\% of the states it occupies
(Appendix~\ref{app:occupancy}). A bit restored to a rail passes at none. No single
bit can pass when the noise of the step that reads it includes one amplitude of
the change: asked in both directions, its response under Gaussian noise is at
most $\Phi(1)-1/2=\uYardBinaryCeiling$, the \emph{binary ceiling}, below the
fluctuation.

\paragraph{Rarely at an instant, often within a window.} A stationary membrane
enters a passing state within \uOccContentLongMs{}~ms, the integration time that
precedes a conscious percept, with probability \uOccHitMinLong{} to
\uOccHitMaxLong{}, even when the region it depends on supplies only
\uOccShareMin{} of its noise variance. At least one of \uOccCarriersFew{} independent
carriers then reaches the target region within such a window with probability at least
\uOccLinkFewLong{}, while at a single instant even \uOccCarriersMany{} carriers
does so with probability as low as \uOccInstantLinkMin{}. That is why P is
stated per window. The independent-carrier sweep also covers shorter windows.
The \uWinPerceptMs{}~ms threshold for perceiving the order of two events
\citep{hirsh1961} supplies a comparison scale: at least one of
\uOccCarriersMany{} independent carriers reaches the other region more often
than not from a window of \uWinLowManyMs{}~ms upward, and at
\uWinPerceptMs{}~ms with probability at least \uWinLinkPercept{}.

\paragraph{Recorded membranes.} Whole-cell recordings from
\uRecCellsQuiet{} excitatory cells of the barrel cortex of awake mice in quiet
wakefulness \citep{kiritani2023} constrain a membrane model's noise, time
constant and slow drive. Applying the response protocol to that fitted model
tests the declared ranges (Appendix~\ref{app:occupancy}). The median cell sits \uRecDistanceMed{} noise
amplitudes below its threshold, farther than the declared \uOccDistanceMin{} to
\uOccDistanceMax{}, and its fitted model passes at \uRecPassMedPercent\% of sampled
states, inside the declared range. That model predicts \uRecRateRatioMed{}
times the median cell's recorded firing rate: recorded membranes fire more
readily than the Gaussian model from which their passing states are read. At a noise share of
\uOccShareMin{} it enters a passing state within \uOccContentLongMs{}~ms with
probability \uRecHitMedLong{}, and at least one of \uOccCarriersFew{} independent
model carriers drawn from these cells reaches the target within that window with
probability at least \uRecLinkFewLong{}.

\paragraph{Readers, shared input and switching nodes.} Three variations leave the
verdict where it is (Appendix~\ref{app:occupancy}). A reader that registers only
whether the membrane fired within the window finds it passing at
\uOccCountPassMinPercent{} to \uOccCountPassMaxPercent\% of its states; if every
cortical reader pooled spikes only over windows longer than a content's time
scale, P would deny unity to cortex, and that would count against P. With
shared input up to \uCorShareTol{} of the noise variance, above the correlation
of neighbouring membranes in quiet wakefulness \citep{poulet2008}, at least one of \uOccCarriersMany{} model carriers supplies a directed reach
within \uOccContentLongMs{}~ms with probability at
least \uCorLinkManyTol{}. And a chip's nodes, which pass through their thresholds
many times in every window, pass at the voltage as a membrane does, since a
change of one noise amplitude moves a crossing by one jitter. The voltage is not
what the chip reads, though. Timing closure keeps every transition outside the
setup-and-hold window of the latch that reads the node \citep{ginosar2011}, so
the latch reads the restored bit, which passes at no state and in no window. The
separation holds at every yardstick from \uYardLow{} to \uYardHigh{}
(Figure~\ref{fig:yardstick}). What separates the membrane from the restored bit
is the distance from threshold at which each is held when it is read: a few
noise amplitudes, against \ueMarginToNoise{}.

\paragraph{Categories.} Categorical contents, such as the dominant percept in
binocular rivalry, have margins in every substrate, so P is stated on the graded
variables from which categories are read, such as the relative strength of
competing percepts. A graded variable stored in a reliable word of bits is read
through margins again.

\paragraph{Gradual replacement.} Replacing neurons one by one with units that
behave exactly as they do tests any substrate condition
\citep{chalmers1995}. The hardest case is a recurrent controller whose
resolution is finer than biological noise, with enough bandwidth and the
natural delay. Its output can respond gradedly, above noise, to a cortical
input, even while every bit inside it keeps a wide voltage margin. P therefore
looks at the carriers of content and their readers at each interface, and its
digital exclusion applies only where margins are maintained there.
Appendix~\ref{app:replacement} works this through, including what preserved
reports would mean.

\paragraph{What the premise rests on.} The case for P is that unified graded
contents must hold one another in place, physically, across their whole range
of variation, and be pulled back into agreement before they change. The formal
results turn that into a precise consequence for readouts held within margins.
The membrane computations, including fits to recorded potentials, show that
cortex has candidate sensitive states. The bridge tests the proposal together
with a calibrated readout of unity, against a model that explains integration
by bandwidth, delay and nonlinear transmission (Section~\ref{sec:tests}). Other
accounts of unity, such as joint access \citep{bayne2010}, make their own
predictions once each is given an implementation and a readout model.

\section{When and how far a coupling enforces agreement}
\label{sec:reach}

P asks two things of the coupling: it must pull the disagreement of unified
contents back before the content changes, and it must reach every pair of
regions whose contents are unified. The first gives the prediction that the
restoration test of Section~\ref{sec:tests} checks; the second says over what
distances that test should find restoration.

\paragraph{Agreement in time.} A correction that arrives after the content has
changed enforces agreement on a content already replaced, so enforced agreement
has a deadline. Two things limit how soon it arrives. It arrives no sooner than
the coupling's causal cone allows: a site can track a variable at another only
after enough rounds of the coupling to place the second site in its causal past.
And it arrives at the coupling's relaxation rate: a coupling that shrinks the
overlap discrepancy by a factor $\kappa<1$ per step brings a discrepancy of
$d_0$ within $\varepsilon$ after $\log(d_0/\varepsilon)/\log(1/\kappa)$ steps,
and one that shrinks it by no more than $\rho$ per step needs at least
$\log(d_0/\varepsilon)/\log(1/\rho)$. In cortex, signal travel typically takes
\ueConeFastMs{} to \ueConeSlowMs{}~ms of the \ueContentMs{}~ms that precede a
conscious percept, so the deadline falls on the relaxation time
(Appendix~\ref{app:window}). P therefore predicts a cortical relaxation time of
at most \ueTauSlowMs{} to \ueTauFastMs{}~ms across the cortex, as signals take
the slower or the faster fibres, and \ueTauLocalMs{}~ms within a posterior zone.
A restoration slower than these counts against P.

\paragraph{Reach.} The regions to be joined lie up to \ueFibreCm{}~cm apart if a
scene's contents span the cortex, and about \ueLocalCm{}~cm apart if they are
confined to a posterior zone. On a sheet of coupled oscillators sharing one
natural frequency, in the harmonic approximation, the variance of the phase
difference between two sites is the noise strength times their \emph{effective
resistance}, the resistance a meter would read if each coupling were a wire of
the coupling's conductance. Under coupling of bounded range the resistance grows
at least logarithmically with distance, the Gaussian form of the absence of true
long-range order in two dimensions \citep{mermin1966}, while a kernel whose tail
falls off more slowly than $r^{-4}$ bounds it at every distance
\citep{chung1951,kunz1976}. A Lipschitz encoder carries phase agreement to
content agreement: at noise strength $D$ the root-mean-square content
discrepancy is at most $L\sqrt{D\,R_{\mathrm{eff}}}$ (Appendix~\ref{app:reach}).
In cortex the long-range coupling is synaptic, since the field of a local source
falls below detection within millimetres (Appendix~\ref{app:field}).

\paragraph{Local unity and switching.} The regions whose contents are unified
may form one patch of cortex, or several patches joined through a hub. Counting
then looks at the carriers entering and leaving the hub. A hub that passes only
records drops out of the graph and leaves the patches disconnected, one way to
realize the switch model of the split brain \citep{bayne2010}. A hub whose
complete input--output response passes the graded test can join the patches,
even if it attends to them in turn, provided its readers' timing and memory
still let disagreement be pulled back within a content window.

The thalamus is the natural candidate hub. Its relay cells fire in two modes
\citep{sherman2001}. In the tonic mode the output follows the input nearly
linearly \citep{lesica2004}. In the burst mode the cell answers with an
all-or-none burst, typically when excitation follows a prolonged inhibition
\citep{lesica2004}, and it can burst again only after a renewed hyperpolarization
\citep{sherman2001}. The protocol of Section~\ref{sec:enforcement}, applied to a
model relay cell with both modes \citep{smith2000} at matched rates, orders
them: within \uOccContentLongMs{}~ms a tonic cell enters a passing state at least
\uRlHitRatioMin{} times as often as a bursting one, in every declared regime
(Appendix~\ref{app:occupancy}). Tonic mode therefore offers more chances for a
passing route, a prediction to test on relay cells recorded in each mode. P
predicts an effect on unity only where that difference decides whether the
whole route meets the window and restoration requirements. The same protocol
applies to a router between analog patches, whose representation and timing
decide which graded changes reach its downstream readers. A bridge across a
putative hub tests that whole route.

\section{Current artificial systems}
\label{sec:ai}

A clocked digital chip stores records protected by noise margins and
updates them through causal connections between gates. When its readouts stay
within the noisy-margin hypotheses, small voltage changes produce responses
below the yardstick. A transformer running on such hardware inherits this for
its internal logical contents, even when its algorithm pulls disagreements
together. A chip tracking the bird holds each
area's estimate as a word of bits, and the two words agree when a step of the
program copies or averages one into the other; between steps, neither moves with
the voltages beneath the other. Hardware whose contents are graded physical
quantities coupled without barriers, such as analog, in-memory or neuromorphic
substrates, can satisfy P. Satisfying it means that such a substrate's contents,
the column currents of an analog crossbar for instance, are held together
physically; it does not determine whether any of them is experienced, or whether
any is like a human percept.

\paragraph{Symbols and physical contents.} The line P draws is between symbolic
and physical content, and the line between digital and analog hardware is its
most common instance. A \emph{symbol}, in the sense the margin lemma makes
precise, is a content read through a noise margin: a physical state whose
identity survives every small enough change of the state that carries it, so two
symbols agree only when a rule makes them agree. A \emph{physical content} is a
graded quantity that the system's own dynamics reads, so its agreement with the
contents it overlaps is produced by the coupling between them. A bit and a spike
count latched at a clock edge are symbols; a spike time, a membrane potential
and the phase of a coupled oscillator are physical contents.

\paragraph{Organisation, not material.} The criterion concerns how a substrate is
organised, not what it is made of. An analog crossbar whose column currents
settle through shared conductances, or an array of coupled electronic or optical
oscillators, couples its contents as a cortical sheet does. A neuromorphic chip
passes if its coupled membrane potentials do. A latched count is judged at its
reader, with that reader's noise, margin and integration window, and a neural
circuit whose readouts kept the same margins would be excluded in the same way.
In analog in-memory accelerators, a layer's
products are currents summed on the lines of a memory array and then digitized:
in a 64-core phase-change chip each row's current is converted into integers,
and the traffic between cores runs on those integers \citep{legallo2023}. The
words passed between cores are tested at their logical readouts; whether the
channel as a whole couples the analog variables of two arrays is tested at
those arrays' readers, as for the cortical bridge.

\paragraph{Why spikes are not bits.} What makes all-or-none spikes graded
carriers is their timing. When a membrane rises through threshold, the moment it
crosses moves continuously with any small input, and receiving cells integrate
spike times as they arrive. A clock alone does not separate the substrates: a
spike time read through a clock still passes near threshold. What a digital
circuit adds is restoration. Each gate drives its output back to a rail, so every
transition a latch reads starts and ends far from any threshold. Clockless logic
fails in the same way: its transition times move with every voltage, but its
values are read from completed codes held at rails (Appendix~\ref{app:digital}).

\paragraph{Leakage and the margin's width.} Supply noise, crosstalk and
temperature do move the voltages beneath digital readouts. While the theorem's
hypotheses hold, their effect on the next logical content is capped by the
margin exception probability. Each gate pulls its output back to a rail, and
the logic network coordinates values across rails; this makes no bit respond to
small changes in another. The width of the margin decides which physical
disturbances the bound covers, and the precision of a represented number is a
separate matter from the voltage margin of each bit
(Appendix~\ref{app:digital}).

\paragraph{Attractor basins.} Cortex has margins of its own. An attractor
network's basin is a dynamical margin: which attractor the network settles in
survives every small enough change. The basin gives the attractor's label a
margin, but it leaves graded the state that carries the label: the position along
a continuous attractor, such as a bump of activity that encodes a direction, and
the membrane potentials and spike times within the basin, which downstream cells
integrate. A cortical circuit whose contents were read only as attractor labels,
far from the basins' boundaries, would fall under the margin lemma as a chip
does, and the weak nudge of Section~\ref{sec:tests} tests which case cortex is
in.

\section{Tests}
\label{sec:tests}

\paragraph{The readout assumption.} A bridge changes a physical mechanism, and
inferring anything about experience from it also needs a model of observation.
\emph{Assumption R}: within the tested interventions, a subject's calibrated
reports of one simultaneous field spanning the two regions remain evidence
about experienced unity. Calibration separates those reports from reports of
local visibility, the ability to report from each region, attention, and
success on each component task. The criterion is fixed in advance and applied
equally to natural coupling, artificial bridges and gradual replacement.
Appendix~\ref{app:bridge} specifies the time-resolved report calibration and
the competing switching account used to assess this readout.

Under R, if a bridge certified to remove P's coupling leaves reports of unity
intact, P and R are challenged together, and the experiment commits to reading
that outcome as a challenge. The same reading applies to gradual replacement.
In animals, matching across two fields measures the integration of information
and tests the mechanism; a human preparation adds reports of unity. Once the
companion has validated it, decoded agreement serves as a neural correlate,
with its decoder held fixed across interventions. The limits of R are stated in
Section~\ref{sec:limitations}.

\paragraph{Separating coupling from information.} In every manipulation of
cortex available so far, graded coupling and information move together, and
stimulating the regions from outside does not separate them. Coherence between cortical regions arises
largely from communication between them \citep{schneider2021}, and where
in-phase transcranial stimulation of two regions raised their synchrony, it
raised directed information flow with it \citep{reinhart2019}. The coupling has
to be supplied instead.

\begin{figure}[t]
\centering
\begin{tikzpicture}[x=1mm, y=1mm, font=\footnotesize,
  box/.style={draw, rounded corners=2pt, align=center, minimum height=8mm,
    minimum width=17mm, inner sep=2pt},
  region/.style={draw, thick, circle, minimum size=12mm, align=center},
  arr/.style={-{Stealth[length=1.8mm]}}]
\node[region] (A) at (8,0) {Region\\A};
\node[region] (B) at (127,0) {Region\\B};
\draw[dashed, thick] (A) -- node[fill=white, inner sep=1pt] {\large$\times$}
  node[above=1.5mm] {natural connection interrupted} (B);
\node[box] (rec) at (8,-22) {record\\multi-unit};
\node[box] (env) at (30,-22) {rectify,\\smooth};
\node[box] (filt) at (52,-22) {shared\\filter};
\node[box] (ana) at (77,-15) {analog,\\cutoff $f_{c,A}$};
\node[box] (quant) at (77,-29) {quantizer,\\step $\Delta$, cutoff $f_{c,Q}$};
\node[box] (out) at (102,-22) {shared\\output stage};
\node[box] (stim) at (127,-22) {stimulator};
\draw[arr] (A) -- (rec);
\draw[arr] (rec) -- (env);
\draw[arr] (env) -- (filt);
\draw[arr] (filt.east) -- ++(3,0) |- (ana.west);
\draw[arr] (filt.east) -- ++(3,0) |- (quant.west);
\draw[arr] (ana.east) -- ++(3,0) |- (out.west);
\draw[arr] (quant.east) -- ++(3,0) |- (out.west);
\draw[arr] (out) -- (stim);
\draw[arr] (stim) -- (B);
\node[box, text width=62mm] (sub) at (104,-45) {artefact subtraction on B's recording:
  loop output through the stimulator-to-contact transfer measured on
  open-loop blocks};
\draw[arr, dotted] (out.south) -- (out.south |- sub.north);
\end{tikzpicture}
\caption{The bridge, one direction of two. Multi-unit activity recorded in
region A is rectified and smoothed, passed through a filter both loops share,
and then either kept analog or quantized, before an output stage both loops
share drives the stimulator in region B. The arm cutoffs $f_{c,A}$ and
$f_{c,Q}$ are varied in both arms.
The displayed pair uses the quantizer's step, the analog cutoff and noise added
in the analog arm to control estimated transfer entropy and task information; the full comparison also
tests both arms at common bandwidths. What leaks from the stimulator into a recording contact
is removed by subtracting the loop's own output, passed through the measured
transfer. The loop from B to A is the same.}
\label{fig:bridge}
\end{figure}
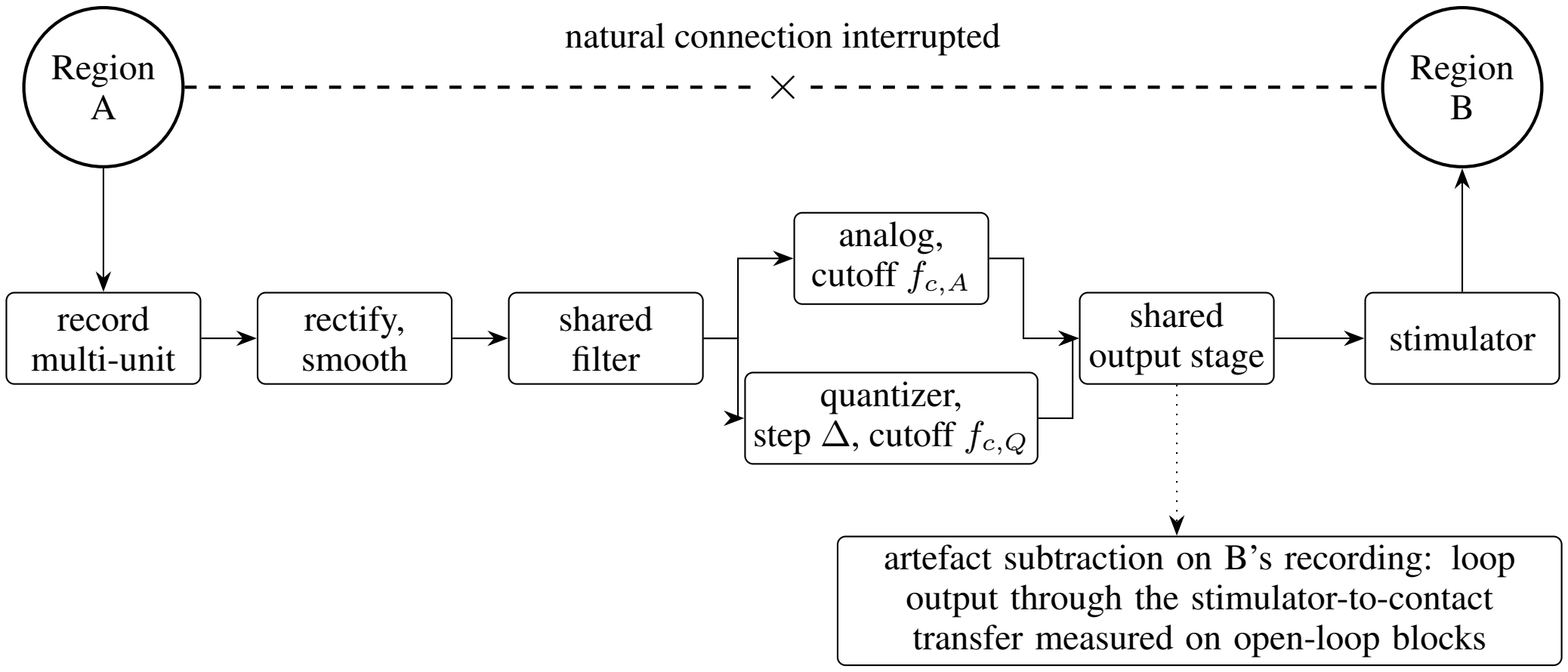

\paragraph{The bridge.} Interrupt the natural connection between two regions,
and reconnect them by stimulating each in proportion to the activity recorded at
the other (Figure~\ref{fig:bridge}). The reconnection runs through one of two
loops.
\begin{itemize}
\item The \emph{analog loop} is an analog filter and amplifier driving the
stimulator, analog end to end, so its output moves with every graded change in
its input.
\item The \emph{quantized loop} is the same filter and amplifier with a quantizer
between them, so its output is read from bits and has a margin.
\end{itemize}
Both loops share the output stage and stimulation path. The design is
factorial: each bandwidth is run with and without the quantizer. Within that
family one pair is chosen to control information, as described next, and
further blocks sweep the quantizer's step at fixed bandwidth and delay.

\paragraph{Matching the information.} In the information-controlled pair, the
analog loop carries no more estimated transfer entropy or task information than
the quantized loop; its bandwidth is lowered to achieve this while it still
settles within the content window, and with held stimuli it also adds noise of
its own, below the level at which it would fail P (Appendix~\ref{app:bridge}). Whether each
loop passes P is a separate question, answered on the full circuit: each
direction is tested at the actual downstream reader, including that reader's
memory and integration time. Transfer entropy counts everything one region's
activity tells about the other's, and the loops could match it and still differ
in how much of the task gets through. So the task variable is also decoded from
the activity each loop evokes in the region it drives, and the loops count as
matched when the analog loop carries no more information than the quantized
one, in total or about the task. Both loops were simulated on a model pair of
regions, with a linear and a nearest-neighbour estimator of each quantity. At a step of
\ueBridgeStepToNoise{} noise amplitudes, a cutoff between \uBrCutoffMin{} and
\uBrCutoffMax{}~Hz matches the linear estimate of transfer entropy in every
simulated regime whose task variable spans at least half a step. At that cutoff
the analog loop carries less task information than the quantized one by either
estimator, and less transfer entropy by the nearest-neighbour one. Matching
these two summaries is a control and leaves the outcome open: the dynamical
alternative below works from the full delivered signal and can still predict
different outcomes for matched loops.

\paragraph{A competing mechanism.} The alternative is a recurrent observer. Each
region's estimate combines its own local evidence with the signal the bridge
delivers, updated with a finite delay, a fitted gain and noise, and a decision
rule reads the difference between the estimates (Appendix~\ref{app:bridge}).
The filter and quantizer enter only through their measured effect on the
signal. The observer's parameters are fitted on pilot blocks and then frozen,
and it is scored on held-out bandwidths, quantizer resolutions and
perturbations, predicting both choices and recovery from disagreement. It can
favour either arm through timing and nonlinearity alone, and gives no special
role to sensitivity inside a margin.

\paragraph{Certifying the contrast.} P asks for a carrier response somewhere
within each content window, so each loop is classified by the probability of
visiting a passing state in each direction, together with the measured
restoration of disagreement. A loop can spend little time in passing states and
still visit them often. Every candidate route counts: threshold crossings,
joint words, repeated samples and residual biological paths. To exclude a loop,
the response bound must cover the complete map to the next readout, memory
included; to include one, the measured carriers must also restore agreement
(Appendix~\ref{app:bridge}). Both arms use the same noise scale, interventions
and content window. A task variable that varies continuously crosses the
quantizer's edges and visits a passing state in almost every window, so the
task holds each stimulus at the centre of a quantizer step for the trial, and
the quantized loop's own record of its input sorts its trials into those that
visited a passing state and those that did not.

\paragraph{Predictions and outcomes.} Take blocks in which the analog bridge
restores the calibrated unity readout. P with R predicts that a quantized
bridge certified to lack the required coupling will lose that readout. The
recurrent observer predicts the readout from the transmitted signals through
its frozen decision rule. The decisive blocks are those in which the two
predictions diverge while local visibility and report ability stay intact.
Preserved unity reports there challenge P with R. An analog advantage there
favours P only if the observer fails to account for it within its
preregistered uncertainty. If both bridges pass the coupling test, equal
performance is what P expects. If the analog bridge fails to restore
integration, the positive control has failed and the comparison is
uninformative. In animals, accuracy constrains the observer's predictions and
the perturbation measurements test P's physical conditions; the experiential
comparison rests on R's calibration in humans. A stable stimulation code can
also be learned as a symbol; a readout restored that way improves over sessions
and is lost when the quantizer's levels are relabelled, whereas one restored by
coupling is present from the first bridged blocks and follows the relabelling
(Appendix~\ref{app:bridge}).

\paragraph{A first preparation.} Closed loops that trigger stimulation at one
cortical site from spikes recorded at another already run for days in behaving
animals \citep{jackson2006,guggenmos2013}; the analog arm replaces the trigger
with a continuous drive. A first preparation places chronic
arrays in two areas that represent a shared variable, such as the visual and
parietal areas that represent the bird's location, interrupts the natural
connection between them at its terminals (Appendix~\ref{app:bridge}), and alternates bandwidth and quantization conditions
across blocks in the same animal. Directed perturbations check for residual
routes before the interruption is treated as a disconnection. Transfer entropy \citep{schreiber2000} is estimated from each block's
recordings, and the step, the cutoff and the analog loop's noise are set on
pilot blocks. The primary
animal readout is behavioural integration: a task requiring the values the two
areas represent to be combined, such as judging whether stimuli in their two
fields match. Blocks
with the connection interrupted and neither loop running come first, as a
positive control: the comparison is informative only if the analog loop restores
some of the integration that interruption removes. The companion's excess
decoded agreement is the neural readout. At the declared effect sizes the
behavioural comparison is the weaker, needing \uBrTrialsBehaviour{} trials per
loop for a pairwise comparison; the factorial design and the equivalence
margins for preserved reports need a power calculation on pilot data. The loops record and stimulate in separate frequency bands, so the
recordings stay readable under a continuous drive (Appendix~\ref{app:bridge}).

\paragraph{A weak nudge should spread.} Nudge a content-bearing variable in one
region, in either direction, by anything from the source's noise amplitude up
to its threshold, and measure the next content read in an overlapping region.
P predicts that within the content window some carrier responds by at least
the declared yardstick, and that the shared variable moves back toward
agreement. Transcranial alternating current and weak intracortical fields are
candidate interventions. The decoded variable is graded, read by the region's
own targets, and calibrated against the source's noise. A response that widens
the disagreement challenges the restoring half of P; a valid upper bound below
the yardstick throughout the window challenges its sensitivity half. The rival
observer is tested on the same intervention time courses.

\paragraph{Agreement should be restored.} Perturb one region and measure how
fast its disagreement with its partners returns to the declared tolerance.
P predicts restoration within the relaxation time of Section~\ref{sec:reach}
for the admissible perturbations, with proportional restoring response in the
linear regime. On an artificial system two kinds of perturbation are
possible. Patching a represented activation changes a logical value and tests
whether the algorithm restores agreement. Nudging an internal physical carrier
within its margin tests the response bound. They act on different variables,
as the replacement analysis shows.

\paragraph{The field's causal cone.} The brain's electric field reaches the
tissue with negligible propagation delay on neural time scales
\citep{gratiy2017}, while synaptic influence
across the cortex takes at least \ueConeMaxMs{}~ms. Re-agreement faster than the
synaptic route allows would reveal a non-synaptic part of the coupling. The
field of a local source falls below detection within millimetres, so the cone is
tested at millimetre distances, and at centimetres P predicts re-agreement
through synaptic coupling, which is graded as well (Appendix~\ref{app:field}).

\paragraph{Split brain.} Callosal section, read as divided perception with
undivided consciousness \citep{pinto2017}, contested \citep{dehaan2020}, or as
consciousness alternating between the hemispheres \citep{bayne2010}, removes
graded coupling and information together, and the remaining subcortical routes
carry both at once: the confound the bridge is built to break.

\section{Related work}
\label{sec:related}

Appendix~\ref{app:related} relates P to accounts that tie consciousness to
biology, to the analog--digital distinction and to field theories.

\paragraph{Indicator properties.} \citet{butlin2023} assess current AI systems
against indicator properties of consciousness, each stated computationally, so
every indicator sits at the grain of an algorithm. P adds one indicator stated
at the grain of graded dynamics, a condition on how the substrate realises the
others, so a system can have every computational indicator and fail P, as a
faithful simulation of cortex does.

\paragraph{Levels of description.} \citet{chandaria2026} distinguish an
algorithm from the intrinsic causal structure of its physical implementation,
and treat substrate requirements as constraints on which implementations can
realise a functional role. P specifies a condition at that physical grain:
content-bearing carriers must respond gradedly above their own noise and
restore agreement within a content window. The relevant reciprocal influence
therefore has a measured amplitude and time scale.

\paragraph{Computational closure.} On the account of \citet{rosas2024}, a
macroscopic level that is informationally, causally and computationally closed
marks emergent software in a physical system. That closure is the property
Section~\ref{sec:enforcement} finds at the content level of a digital system,
and P reads it the other way round: a level closed off from the graded state
beneath it is one whose agreement is computed, not enforced.

\paragraph{Designed to suppress its physics.} \citet{kleiner2024} argue that if a
system's physical dynamics is relevant to its consciousness, processors designed
to suppress deviations from their computational dynamics cannot be conscious.
The margin lemma states that suppression formally, and this paper adds a scale
fixed by the parts' own noise, which counts systems instead of asking whether
physics is relevant at all, a contraction condition, and a test in cortex.

\paragraph{Integrated information.} Integrated information theory also denies
experience to digital simulations of a brain \citep{tononi2015,findlay2024},
through the causal structure of the hardware at the grain of its logic gates.
P proposes sensitivity and restoration of graded content-bearing carriers as
its constitutive condition, evaluated through the same response protocol on
model membranes and logic nodes.

\paragraph{What physical tests can tell us.} \citet{love2026} argues that
third-person science cannot resolve why physical processes are experienced or
settle the attribution of experience to another system, while its findings can
inform practical judgments about that attribution. This paper works within
that distinction: P is a proposed necessary condition for the unity of contents
already taken to be conscious, and the bridge tests its physical mechanism
together with an assumption about reports. Neither the response bounds nor
their experimental tests solve the hard problem. A Russellian-monist reading,
on which the intrinsic nature underlying physical dynamics matters to
experience \citep{alterpereboom2023}, is compatible with this use of measured
dynamics to inform judgments about other systems; P does not identify that
intrinsic nature.

\section{Limitations}
\label{sec:limitations}

\begin{itemize}
\item \emph{The premise.} P is a premise and is not derived from the dynamics;
the cortical tests bear on whether it holds. It is necessary for unity and not
sufficient for consciousness: coupled pendulums satisfy it. It constrains how a
system's conscious contents are held together and is silent on which contents
are conscious and what they are like. An analog crossbar that passes P holds its
column currents together physically, which makes none of them an experience,
still less one like a human percept.

\item \emph{Wholeness and counting.} Wholeness does not entail counting or
contraction. Counting is a hypothesis about how unity is realized, stricter
than ordinary causal dependence and stricter than failure to split into
independent parts. The logical states of a digital network depend causally on
one another, and a field may have a closed effective description. Our reasons
for asking for sensitivity across the whole admissible range motivate P but do
not prove that experience requires it. The gas analogy supports comparing
coupling with fluctuations, not identifying physical clusters with subjects.
Rejecting counting leaves the response bounds standing and removes their
reading in terms of experience.

\item \emph{Grain and functionalism.} A functional account that includes the
same response and restoration criterion agrees with P. Accounts built on
temporal organization, nonlinear transmission or joint access can still reject
its claim about what unity consists in. Matching two information summaries
leaves those organizations different, so a successful alternative model
remains a competitor, even when it tells the loops apart.

\item \emph{Readouts and outcomes.} R is an additional assumption linking
calibrated reports to unity under the interventions tested. Behaviour can
integrate information without the experience at issue here, so an animal
matching task does not establish experiential unity, and a human report of
unity needs visibility, attention and report ability controlled. A null result
challenges P with R only when a bridge certified to lack the required coupling
preserves the calibrated unity readout, with enough power to establish
equivalence; giving up R would also give up the behavioural inference in
gradual replacement. The proposed experiment cannot settle P independently of
every readout assumption. Calibration against externally alternating stimuli
constrains the report model but does not establish that those stimuli produce a
particular experience, and switching faster than the calibrated temporal
resolution can remain indistinguishable from simultaneous experience in both
reports and recordings, which leaves the comparison inconclusive. An advantage
for the analog arm is not enough evidence for P on its own, since bandwidth,
delay and nonlinear transmission may explain it; the comparison needs
predictions that diverge from the fitted alternative. If both bridges pass,
equal outcomes are compatible with P. The positive control requires the analog
loop to restore integration, stimulation can recruit cells synchronously or
antidromically, and the recorded envelope samples only part of a region's
carriers.

\item \emph{Human evidence.} The experiential comparison needs a human in
whom the natural connection between two regions is interrupted and a bridge
restores it. Intracranial recordings made for clinical monitoring leave that
connection intact, and callosal section cannot be reversed, so the human arm
awaits a clinical preparation that allows it, and the readout and the coupling
classification still have to be validated in humans. The animal experiment
tests P's physical conditions in the meantime. A hypothesis that ties unity to
a particular tissue would be a different proposal from P's organizational
criterion, and the electronic bridge leaves it untested.

\item \emph{Hardware and contents.} The digital exclusion needs the margin,
Lipschitz and admissible-change hypotheses to hold at the actual next readout,
and at a cortical interface a high-precision converter can pass on
perturbations above biological noise even though the processor's internal bits
keep large margins (Appendix~\ref{app:digital}). Which variables a system's own
dynamics reads is settled system by system from its circuitry, and the margin
lemma takes it as given; a cortex whose unified contents were attractor labels
alone would fail P. Confirming the predictions for artificial systems checks
that hardware runs inside its margins and leaves P untested; the tests of P are
the cortical ones.

\item \emph{Models.} The cortical estimates model one integrate-and-fire
membrane under white noise over declared ranges, and the recorded check covers
one area of one species in one dataset (Appendix~\ref{app:occupancy}). The
bridge simulations use a one-directional transmission model with no spikes,
stimulation artefact or plasticity, and leave the rival observer unfitted
(Appendix~\ref{app:bridge}). Phase agreement over distance holds in the harmonic
approximation, the relaxation time of cortical coupling is unmeasured, and the
field's contribution across centimetres is a quantity to be measured
(Appendices~\ref{app:reach}, \ref{app:window} and~\ref{app:field}). The scope of
each model is stated with it.

\end{itemize}

\section*{Data and code availability}

The Lean development, simulation scripts, tests and saved numerical summaries
are maintained in the GitHub repository
\href{https://github.com/bobaseb/coupling_gated_cortical_coherence}{\nolinkurl{bobaseb/coupling_gated_cortical_coherence}}.
The formalization uses Lean 4.34.0-rc2 and Mathlib commit
\texttt{5ce203ecd53f8c3e47ee5530d7c86b94a55f0183}. Publication simulation
values are generated from saved summaries without rerunning production sweeps.
The whole-cell recordings are those of \citet{kiritani2023}, deposited on
Zenodo under CC BY 4.0
(\href{https://doi.org/10.5281/zenodo.7833080}{doi:10.5281/zenodo.7833080});
the repository fetches and verifies them, contains the analysis, and does not
redistribute the recordings.

\section*{Funding and competing interests}

This research received no external funding. The author declares no competing
interests.

\section*{Use of AI tools}

AI assistance to this work was substantial and is not separable by task.
Several coding assistants and chat interfaces were used in an interleaved way
throughout: Google's Antigravity CLI (Gemini 3.1 Pro, Claude 4.6 Opus, Claude
4.6 Sonnet), OpenAI's Codex CLI (GPT-6 Astra and Sol; GPT-5.6 Terra, Luna and
Sol), Claude Code (Claude Opus 5 and Opus 5.5), Gemini Pro through its web
interface, and Anthropic's Fable and DeepSeek v4 Flash through OpenRouter,
accessed with the Hermes CLI. Between them they contributed to the Lean
development, the simulation and analysis code, and the drafting and revision of
this paper. Because the tools were used in combination and in alternation, no
section, proof, figure or result is attributable to any one of them, and none is
claimed to be. The author is responsible for all content, including everything
a tool produced. Machine checking establishes the stated Lean results under
their hypotheses; it does not validate biological interpretations or replace
scientific review of generated code and prose.

\appendix

\section{Reach: resistance, encoders and simulations}
\label{app:reach}

The logarithmic growth is a lower bound for every kernel of bounded range. Group
the sites into shells around a site $a$, so that the coupling joins only sites
in the same or adjacent shells. The shells then act as conductors in series,
and the effective conductance from $a$ to any site beyond shell $n$ is at most
$\bigl(\sum_{k<n} 1/C_k\bigr)^{-1}$, where $C_k$ is the coupling crossing from
shell $k$ to shell $k+1$. On a planar sheet
the perimeter of shell $k$ grows linearly in $k$, so $C_k \le c\,(k+1)$ for a
constant $c$ set by the kernel's strength and width, and the effective
resistance is at least $\log(n+1)/c$.
Widening the kernel enlarges its shells and raises $c$, which slows the growth
and leaves it unbounded. Distance-independent agreement on a sheet therefore
needs coupling of unbounded range.

A tail slower than $r^{-4}$ bounds the resistance at every distance. Run a chain
of site sets out from $a$ through discs of radius $2^j$ and back in to $b$, the
two widest discs spanning the separation. The phase difference across $a$ and
$b$ telescopes through the discs' mean phases, and the drop between the means of
two consecutive discs is bounded by the coupling energy between them, shared
among the pairs of their sites. A disc of radius $2^j$ on a planar sheet holds at
least $\alpha\,4^j$ sites, and a kernel $K(r)\gtrsim r^{-(2+\sigma)}$ couples
two sites of consecutive discs by at least $\beta\,2^{-(2+\sigma)j}$. The
number of pairs grows as $16^j$ and their coupling falls as $2^{-(2+\sigma)j}$,
so the drops shrink geometrically with ratio $q=2^{-(2-\sigma)/2}$, which is
below one for $\sigma<2$, and the effective conductance is at least
$(1-q)^2\alpha^2\beta/8$ however far apart $a$ and $b$ lie.

Both results match classical potential theory. Imagine a random walker on the
lattice that jumps between sites with probabilities proportional to the kernel,
which is the same at every site. The resistance from a site to infinity is
infinite exactly when that walker is sure to return to its start, that is, when
the walk is recurrent \citep{doyle1984}. Shorting every site outside a disc
around $a$ can only lower the resistance from $a$ to a site $b$ beyond the disc,
so under recurrence that resistance grows without bound as $b$ recedes. A
symmetric kernel of finite second moment, which includes every tail steeper
than $r^{-4}$, gives a recurrent walk in two dimensions \citep{chung1951}. The
bound above is the matching statement for tails slower than $r^{-4}$, whose
walks escape. The same threshold holds beyond the harmonic approximation: the
plane rotator in two dimensions with coupling falling as $r^{-\alpha}$,
$2<\alpha<4$, has true long-range order at low noise \citep{kunz1976}, which
short-range coupling forbids. With short-range coupling the plane-rotator sheet
has a Kosterlitz--Thouless transition \citep{frohlich1981}, an order--disorder
crossover that the simulations below locate. When natural frequencies differ
from site to site, short-range coupling fares worse still: phases then
desynchronize in every dimension up to four \citep{hong2005}.

Two further properties bound the resistance from above. Adding coupling never
raises it, and a direct coupling caps it at its reciprocal. Across a finite
cortex a wide short-range kernel and a slow tail differ by a slowly growing
logarithm, so telling them apart takes a measurement of the kernel's second
moment as well as of its tail.

An encoder that reads the phases of a small neighbourhood relative to the phase
at its centre does better than the Lipschitz bound of Section~\ref{sec:reach}.
It reports one content at every site of a travelling plane wave or a winding,
whatever the gradient, and for a wave plus a departure from it its discrepancy
between two sites is at most its Lipschitz constant times the departure's
relative readings there, so it pays for the local roughness of the field and
for nothing else. Both bounds read one oscillator population per content patch.
Across centimetres, where two territories describing one quantity need not be
neighbours on the sheet, that reading is an assumption, the
\emph{phase-to-content assumption}: each territory's content is read, by
encoders of Lipschitz constant $L$ that are equal where territories overlap,
from the phase of one oscillator population assigned to it, so that the phase
agreement of the two populations bounds the agreement of the two contents. It
is a modelling choice about cortex, since the coupling of a field is spatial
while two territories describing one quantity need not be neighbours. Under it
the coupling's reach bounds phase disagreement between distant territories
directly and content disagreement through it.

Simulated sheets at identical frequencies, of side \uSideSmall{} and
\uSideLarge{}, with nearest-neighbour, exponential and power-law kernels of
tail exponent $\sigma=1$ and $\sigma=3$ at a common row sum, follow the harmonic
identity in the ordered phase. The measured phase variance is at most
\uHarmonicRatioLow{} times $D\,R_{\mathrm{eff}}$ at $D=\uNoiseLow$ and at most
\uHarmonicRatioMid{} times at $D=\uNoiseMid$, the excess rising with noise as
the cosine coupling softens, and a logarithm fits its growth with distance
better than a line in \uLogarithmicRuns{} of the \uOrderedRuns{} runs at those
noise levels. At $D=\uNoiseHigh$ the nearest-neighbour sheet disorders: the
mean chord discrepancy $\langle 1-\cos(\theta_a-\theta_b)\rangle$ at the
largest separation is \uChordNearestHigh{}. The exponential and $\sigma=1$
sheets stay ordered at that noise (\uChordExponentialHigh{} and
\uChordSigmaOneHigh{}), and the $\sigma=3$ sheet nearly disorders
(\uChordSigmaThreeHigh{}), so the kernel's width sets the order--disorder
crossover as well as the rate of decay. Exact resistance sums at sheet sides
\uScalingSideA{}, \uScalingSideB{} and \uScalingSideC{} separate width from
tail. The exponential kernel, with \uStiffnessRatio{} times the
nearest-neighbour stiffness, gives resistance at half the side of
\uFarExponentialA{}, \uFarExponentialB{} and \uFarExponentialC{}, still
growing; the $\sigma=1$ tail gives \uFarSigmaOneA{}, \uFarSigmaOneB{} and
\uFarSigmaOneC{}, and the $\sigma=3$ tail, steeper than $r^{-4}$, gives
\uFarSigmaThreeA{}, \uFarSigmaThreeB{} and \uFarSigmaThreeC{}, growing as a
short-range kernel does.

\paragraph{Scope.} Phase variance equals effective resistance in the harmonic
approximation at identical natural frequencies. The logarithmic lower bound is
proved for kernels of bounded range, and the bound under a tail slower than
$r^{-4}$ for a sheet that supplies the site counts and couplings of a dyadic
chain of discs. Unbounded resistance under a kernel of finite second moment is
the classical recurrence criterion on the lattice; logarithmic growth is
established numerically. Above the order--disorder crossover the harmonic
identity fails. One oscillator population per content patch is a modelling
choice about cortex.

\section{Agreement in time for cortex}
\label{app:window}

The causal cone is stated precisely as follows: a report at one site that tracks
a variable at another to within $\varepsilon$, for two values more than
$2\varepsilon$ apart, is possible after $T$ rounds of the coupling only if the
second site lies in the first site's causal past for $T$ rounds.

The longest cortico-cortical fibres run
about \ueFibreCm{}~cm \citep{nunez2014}. Callosal axons conduct at median
velocities of \ueVelocitySlow{} to \ueVelocityFast{}~m/s, and the fastest of
them at up to \ueVelocityMax{}~m/s \citep{caminiti2009}. A chemical synapse
adds about \ueSynapseMs{}~ms \citep{katz1965,sabatini1996}. The earliest a
synaptic signal can cross the cortex is therefore \ueConeMaxMs{}~ms, along the
fastest axons, and typical arrival takes \ueConeFastMs{} to \ueConeSlowMs{}~ms.
For the time scale of a content, take the unconscious integration that precedes
a conscious percept, which lasts up to \ueContentMs{}~ms \citep{herzog2016}.
Count agreement as reached when disagreement has fallen \ueReduction{}-fold,
decaying exponentially. Agreement then arrives in time when the coupling's relaxation
time is at most \ueTauSlowMs{}~ms with typical arrival along the slower fibres,
and \ueTauFastMs{}~ms along the faster. Over a localized extent of
\ueLocalCm{}~cm the earliest arrival is \ueConeLocalMaxMs{}~ms, typical arrival
along the faster fibres is \ueConeLocalFastMs{}~ms, and the relaxation time may
reach \ueTauLocalMs{}~ms. Signal travel thus uses only a small
part of the time available, and whether agreement arrives in time depends on how fast
the coupling settles.

\paragraph{Scope.} The deadlines are proved for a given contraction
factor, and identifying that factor with the coupling's spectral gap is linear
response. The relaxation time of cortical coupling is unmeasured, and agreement
is read as a declared reduction factor of disagreement.

\section{A single input and noise that changes with the state}
\label{app:noise}

\paragraph{A neuron in numbers.} Suppose an
input $\Delta V$, too small to fire the cell on its own, arrives while the
membrane potential is rising through threshold at rate $\dot V$. It moves the
spike by $\Delta V/\dot V$. Voltage noise $\sigma_V$ jitters the spike by
$\sigma_V/\dot V$. The shift therefore exceeds the jitter exactly when
$\Delta V$ exceeds $\sigma_V$, whatever the slope, and spike generation adds
little noise of its own \citep{mainen1995}. A unitary excitatory potential
between cortical pyramidal cells averages \ueEpspMv{}~mV, with a coefficient of
variation of \ueEpspCv{} \citep{markram1997}, and the membrane noise near
threshold is \ueMembraneNoiseMv{}~mV \citep{jacobson2005}. Counting the input's
own variability as noise, one such input shifts the spike by
\ueCorticalShiftToJitter{} times its jitter, a response of \ueCorticalTV{}.
Every input larger than \ueEpspPassMv{}~mV passes, up to the input that fires
the cell.

\paragraph{Noise whose law changes with the state.} When the law of the noise
changes with the state, as the variance of a spike count does, a larger change
still moves the content at least as much as a smaller one on each side of the
state, provided the laws have a monotone likelihood ratio, as exponential
families in their natural parameter do: such laws cross once along the parameter the region moves. The
criterion of Section~\ref{sec:enforcement} is then met exactly when a change of
one noise amplitude up and one down both reach the fluctuation.

\section{Counting in detail}
\label{app:count}

\paragraph{The logic node.} In the declared Gaussian model a change of one
amplitude toward the threshold moves a restored bit by the fluctuation only
at half an amplitude from the threshold, \ueGradedWindowPercent\% of the margin's width.
When both directions are admissible, their smaller response stays below the
fluctuation at every distance, by the single-bit ceiling. The noisy margin
theorem supplies the more general exclusion whenever the exception probability
is below the yardstick and an admissible perturbation fits inside the effective
margin. A readout that meets those hypotheses at every state in a window fails
throughout the window.

The circuit still passes on changes of logical state, and crosstalk and supply
noise still move its voltages. Counting isolates a reliable record only with
respect to the stated physical interventions; both kinds of interaction remain
in the full description of the chip. A reader that integrates several
decisions is judged on its complete next-readout map, as in
Appendix~\ref{app:bridge}.

\paragraph{Effective descriptions and causal dependence.} At the logical
level a digital circuit has an update $b'=g(b)$. The swap
$b'_1=b_2,\ b'_2=b_1$ couples its two bits causally: flip either input and the
other output flips. Computational closure keeps this dependence and discards
the voltage differences within a logical state. Closure, and ordinary failure
to split into independent parts, therefore answer a different question from
counting, which asks which physical changes that leave the content intact still
reach another carrier above noise. A digital circuit's records are isolated in
that sense while their logical values depend on one another.

A field can also have a closed effective description. Its case for P rests on
how its selected carriers actually respond and restore. For every substrate,
the content variables, their noise, the admissible interventions and the
reader's integration time are fixed before the test. These choices give the
count a physical meaning, and give a critic the quantities with which to
challenge it.

\section{Gradual replacement}
\label{app:replacement}

The strongest replacement is a recurrent digital controller that reproduces
the relevant cortical dynamics to within biological noise, with enough
bandwidth and the natural delay. Its converters resolve changes smaller than
the noise on its cortical input, and its output drives the same downstream
readers. Replacing neurons one by one with such units preserves functional
organization at the grain used to predict behaviour \citep{chalmers1995}.

Two interventions need to be kept apart. Changing the cortical input by one of
its noise amplitudes can move many quantization levels and change the
controller's output. Changing the voltage of an internal bit by one of its own
noise amplitudes, inside its margin, leaves the next logical content almost
unchanged. The margin theorem bounds the second under its hypotheses; more
numerical precision makes the first finer without narrowing any internal bit's
margin.

P claims that the internal realization of content matters too. The motivation
is mutual constraint among graded carriers (Section~\ref{sec:enforcement}), and
the demanding consequence is that an accurate logical emulation can reproduce
the dynamics of content while lacking that internal relation. Applying this to
a hybrid means first identifying which internal variables actually carry the
relevant contents. Where the controller only relays signals between cortical
carriers, those carriers' responses to one another are measured through the
whole channel. A finely quantized channel may pass every admissible cortical
change; being digital supplies no exclusion on its own.

The resolution sweep therefore does two jobs. It tests the rival observer's
prediction that performance improves as transmission error and delay shrink,
and it finds where, if anywhere, the cortical interfaces cross the coupling
criterion. If the finest bridge passes P there, equal readouts fit both
accounts. If it fails throughout the relevant windows while the unity readout
stays intact, P is challenged together with R.

The readout assumption is the same for gradual replacement and for the bridge.
Taking unchanged reports as evidence of unchanged unity commits P with R to
that challenge. A version of P that lets unity change behind perfectly
preserved reports rejects R for those interventions and forfeits this
behavioural test. Which package to hold is chosen before the experiment and
stays fixed whatever the outcome.

\section{The occupancy computation}
\label{app:occupancy}

\paragraph{What the membrane is asked.} The membrane's next content is the time
of its first spike within \uOccNextShort{} or \uOccNextLong{}~ms, and every
change of one to \uOccShiftMax{} noise amplitudes, in either direction, must move
that content by the fluctuation. Its time constants span the in vivo
high-conductance state and its rates the sparse rates of awake cortex. The
passing fractions of Section~\ref{sec:enforcement} are for a region that
supplies all of the membrane's noise. A bit restored to a rail at the logic
node's margin passes at none of its states, and its largest response over them
is below $10^{-\uOccBitOrders}$. The binary ceiling stays below the fluctuation
under every symmetric noise law with one peak that puts less than twice the
fluctuation of its mass within one standard deviation of its centre, logistic
and Laplace noise included, as shown at the end of this appendix. A graded
content clears the fluctuation by a wide margin: at its best state the membrane
responds by at least \uYardBestMin{} in every regime and at every noise share.

\paragraph{Windows.} For independent carriers the chance that none passes within
a window falls geometrically with their number: with \uOccCarriersMid{} carriers
some carrier passes within \uOccContentShortMs{}~ms with probability at least
\uOccLinkMidShort{}. Reading the spike time through a clock of
\uOccLatchShortMs{} or \uOccLatchLongMs{}~ms leaves the passing fraction
unchanged. The value a latch reads links in no window of any length.

\paragraph{Readers that ignore spike times.} A reader that registers only whether
the membrane fired within the window, and discards every spike time, passes with
a next content of \uOccNextShort{}~ms at the same share of states in every
regime as a reader of spike times. At a membrane a few amplitudes below
threshold, what a change of one noise amplitude moves is the chance that it
fires within the window, and a spike count registers that; a count responds at
least as much as this reader, since whether the membrane fired is a function of
the count. So P classes a cortical membrane as a graded carrier whether its
readers integrate spike times at the grain of milliseconds, as the evidence of
Section~\ref{sec:cover} indicates, or pool spikes over the content's window.

\paragraph{Shared input.} In the barrel cortex of awake mice, the membrane
potentials of neighbouring layer~2/3 cells correlate at zero lag by
\ueVmCorrelationQuiet{} on average during quiet wakefulness and by
\ueVmCorrelationWhisk{} while the animal whisks \citep{poulet2008}. The model
gives every membrane a shared component carrying a fraction $c$ of its noise
variance, so that two membranes correlate by $c$ and each keeps its own law. At
least one of \uOccCarriersMid{} such carriers enters a passing state within
\uOccContentLongMs{}~ms with probability at least \uCorLinkMidTol{} for every
share up to $c=\uCorShareTol$, in every regime. Both measured correlations lie in
that range. The chance of a window without a link grows with the share, so it
is at most \uCorMissB{} at the whisking correlation and \uCorMissC{} at the
quiet one. The same recordings show that the input carrying a membrane to its
threshold is mostly its own: in the 20~ms before a spike the spiking cell
depolarizes by \uePreSpikeMv{}~mV and its neighbour by
\ueNeighbourPreSpikeMv{}~mV \citep{poulet2008}. The model shares that approach
in the same proportion as the rest of the fluctuation, so near threshold it
correlates the carriers more than the recordings do.

\paragraph{Switching nodes.} Take a \uSwClockGHz{}~GHz clock and nodes that
switch in \uSwActivityLow{} to \uSwActivityHigh{} of its cycles, each transition
lasting \uSwTransitionPs{}~ps. If a node's next content were the time of its
crossing, the node would pass on the rising half of each transition, at
\uSwNodePassMinPercent{} to \uSwNodePassMaxPercent\% of its states, within the
membrane's range, and within every window of \uOccContentShortMs{}~ms except with
probability below $10^{-\uSwNoTransitionOrders}$. By the carrier condition of
Section~\ref{sec:cover}, though, a node's next content is what its latch reads
at the clock edge, the node at its rail. The crossing a latch discards is
exactly the content a membrane delivers when its readers integrate spike times
as they arrive. The separation holds for count readers too: a reader that
registered only whether a node switched within a cycle would take a quantity
fixed by the node's logical inputs, which are restored bits, moved by its noise
only through the margin exception probability.

\paragraph{A thalamic relay cell.} The integrate-and-fire-or-burst model
\citep{smith2000}, with its published parameters, adds to the membrane a
low-threshold calcium current that flows above $-60$~mV, inactivates there and
recovers below it. Noise gives the passive membrane a standard deviation of
\uRlSigmaLow{} or \uRlSigmaHigh{}~mV, the unit of every change. In burst mode a
constant current holds the membrane below the calcium threshold, where the
current recovers and noise that carries the membrane past the threshold sets
off a burst; in tonic mode it holds the membrane above, the current stays
inactivated, and the cell is an integrate-and-fire membrane. In each mode the
current is calibrated to a rate of \uRlRateLow{} or \uRlRateHigh{}~Hz, and the
next content is the first spike time within \uOccNextShort{} or
\uOccNextLong{}~ms, as for the cortical membrane, with the calcium current's
state kept under each change. At an instant the two modes pass at similar
shares of their states, \uRlTonicPassMinPercent{} to
\uRlTonicPassMaxPercent\% in tonic mode and \uRlBurstPassMinPercent{} to
\uRlBurstPassMaxPercent\% in burst mode. A bursting cell's passing states lie in
and around its bursts, which are rare, while a tonic cell's lie below its spike
threshold, where it spends the time between spikes. Within
\uOccContentLongMs{}~ms a tonic cell enters a passing state with probability
\uRlTonicHitMin{} to \uRlTonicHitMax{}, and a bursting cell with probability
\uRlBurstHitMin{} to \uRlBurstHitMax{}. At matched noise, rate and window the
tonic cell's chance is at least \uRlHitRatioMin{} times the bursting cell's,
within \uOccContentShortMs{}~ms as well. Probability is propagated exactly on a
grid in membrane potential and inactivation, and a run at half every grid step
moves no visit probability by more than \uRlResolutionPercent\%.

\paragraph{Recorded membranes.} The recordings \citep{kiritani2023} hold
\uRecCellsTotal{} cells of layers 2/3 to 5 of the barrel cortex of awake
head-restrained mice, with quiet wakefulness, free whisking and touch scored from
whisker filming; the excitatory cells are the membranes the model describes.
Spikes are detected by the authors' criterion for each cell, a cell's threshold is
the median potential at spike onset, and each spike, from onset to
repolarisation, counts as a failing state, as the model's refractory states do.
The awake potential moves on two time scales: fluctuations with a correlation
time of \uRecFastMsLow{} to \uRecFastMsHigh{}~ms, and a wander over hundreds of
milliseconds that carries much of its variance. One time constant fitted to both
misses the fast fluctuations that set the next spike, so the potential is split
into its running mean over \uRecSlowMs{}~ms and a fast remainder. The noise
amplitude and the model's time constant are those at which the model membrane,
analysed exactly as the recording is, has the remainder's spread and correlation
time. Within a next-content window the membrane is taken to be the model membrane
with its mean held at the running mean's current value, which supplies the law
of the next spike time that a single recorded path does not. Across the
\uRecCellsQuiet{} cells with at least \uRecMinStateS{}~s of quiet wakefulness, the
tenth to ninetieth percentiles run from \uRecDistanceLow{} to
\uRecDistanceHigh{} noise amplitudes below threshold, from
\uRecPassLowPercent{} to \uRecPassHighPercent\% of states passing, with
\uRecPassInsidePercent\% of cells inside the declared range, and from
\uRecHitLowLong{} to \uRecHitHighLong{} for a passing state within
\uOccContentLongMs{}~ms at a noise share of \uOccShareMin{}; for
\uRecHitBelowPercent\% of cells that chance is below the least declared regime's,
\uOccHitMinLong{}. During free whisking (\uRecCellsWhisk{} cells) the median cell
sits \uRecDistanceMedWhisk{} amplitudes below threshold and enters a passing state
within the window with probability \uRecHitMedLongWhisk{}. Splitting at
\uRecSlowAltMs{}~ms instead gives a median passing share of
\uRecPassMedPercentAlt\% and a median visit probability of \uRecHitMedLongAlt{}.
For the median cell the model predicts \uRecRateRatioMed{} times the recorded
firing rate, and it comes within a factor of two for \uRecRateWithinTwoPercent\%
of cells: recorded membranes fire more readily than a Gaussian membrane at the
same distance, and the passing states are read off that Gaussian description. None
of the \uRecTimedSweeps{} sweeps timed to the second holds two cells recorded at
once, so the share of input that neighbouring cells hold in common stays declared.

\begin{figure}[t]
\centering
\includegraphics[width=\linewidth]{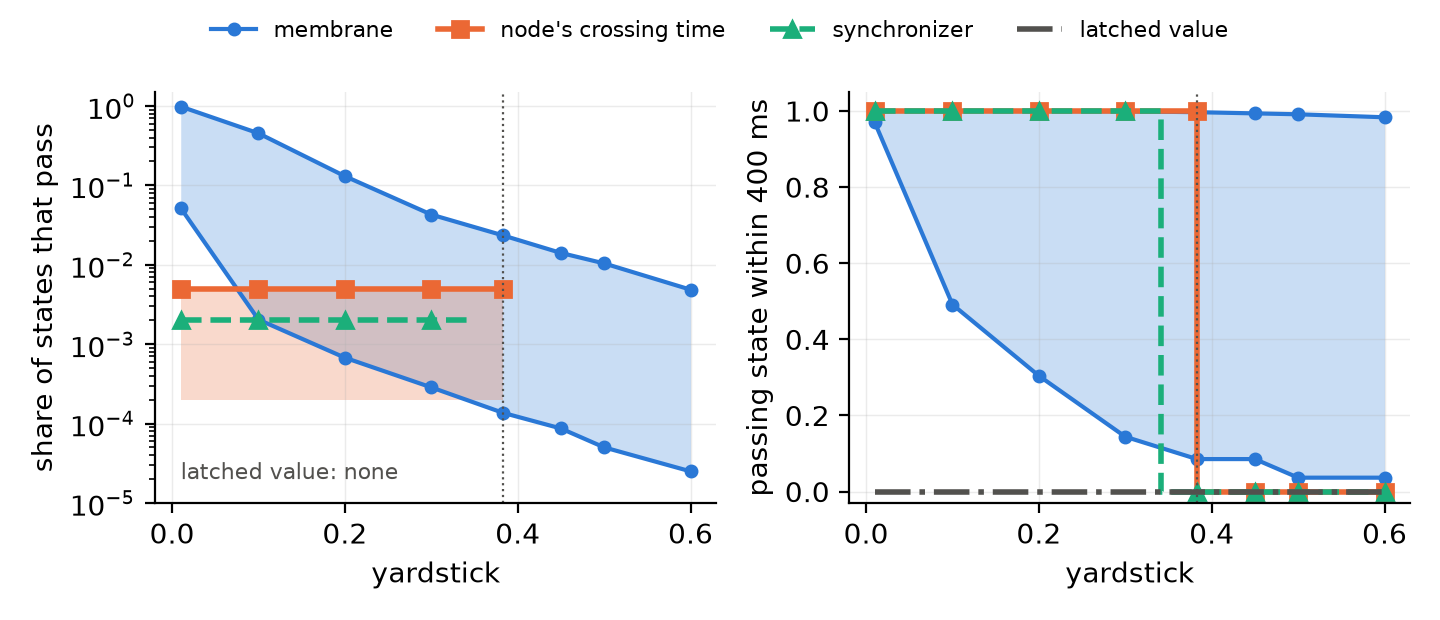}
\caption{One protocol at every yardstick. Left: the share of occupied states at
which every admissible change moves the next content by at least the yardstick.
Right: the chance of entering such a state within \uOccContentLongMs{}~ms. The
membrane is a band over every declared regime and, on the right, every noise
share. A switching node's crossing time is a band over the declared activity
factors; it passes exactly at the fluctuation (dotted) and at no higher
yardstick. The synchronizer's share is the upper bound $T_W f_D$, at the
yardsticks one bit can reach, up to $\Phi(1)-1/2$. The value a clocked latch
reads passes at no state and in no window.}
\label{fig:yardstick}
\end{figure}

\paragraph{The yardstick.} The separation of the membrane from the value a latch
reads holds at every yardstick from \uYardLow{} to \uYardHigh{}
(Figure~\ref{fig:yardstick}), not only at the fluctuation. Across that range the
latched logic node passes at none of its states, and the membrane enters a
passing state within \uOccContentLongMs{}~ms with probability at least
\uYardHitMinHigh{} at the highest yardstick, and at least as often at every lower
one. Below $\Phi(1)-1/2$ one bit can reach the yardstick, so there a
synchronizer's first stage can pass, at no more than \uSwSyncPassPercent\% of its
samples. The formal results take the yardstick as a parameter and hold at every
value of it. The fluctuation is the natural choice because it makes
\emph{large} mean what it means for the carrier itself: a change that moves the
content by as much as the content moves of its own accord.

\paragraph{Method.} The membrane is an Ornstein--Uhlenbeck process in units of its own stationary
standard deviation, with the threshold at zero. After a spike it is refractory
and then reset to its mean, and the mean is calibrated so that the stationary
rate equals the declared rate. Probability is propagated on a voltage grid
through the exact Ornstein--Uhlenbeck step, and a crossing between two sampled
times is counted with the Brownian-bridge probability
$\exp(-2xy/s^2)$ for sub-threshold samples $x$ and $y$ and step deviation $s$.
Nothing is sampled. From each grid state, the law of the first spike time in
the window, with its absence as one more outcome, is propagated in one pass, and
the response to a change is the total-variation distance between two such laws.
A state passes when every admissible change moves the law by at least the
fluctuation, where a change is admissible if it is at least one noise amplitude
of the carrier and does not carry the membrane across threshold. The fraction of
occupied states that pass is the stationary mass of the passing states. The
probability of entering a passing state within a window is computed on the same
chain with the passing states made absorbing. A carrier that supplies a share
$\varphi$ of the membrane's noise variance has noise amplitude $\sqrt{\varphi}$
in the membrane's units, and its changes are scaled accordingly. The bit is a
carrier restored each step to a rail at a declared margin, read after one step of
unit Gaussian noise, with occupancy given by that noise around the rail. The
same computation is repeated at yardsticks from \uYardLow{} to \uYardHigh{} in
place of the fluctuation, at every regime and noise share. For correlated
carriers, each membrane is the sum of a shared Ornstein--Uhlenbeck component of
variance $c$ and a private one of variance $1-c$, both with the membrane's time
constant. Given the shared path the carriers are independent, so the
probability that none of $K$ passes within a window is the average of
$(1-h)^K$ over shared paths, where $h$ is one carrier's chance of passing given
the path. For each of \uCorPaths{} shared paths from a fixed seed, the
membrane's probability is propagated through the exact step with the private
noise, its centre moved by the shared path's increment, after a burn-in of five
time constants. Halving
both the grid spacing and the time step changes the passing fraction by
\uOccResolutionPercent\%, and the correlation of two carriers' passing by at
most \uCorResolutionRho{}.

Correlation lowers the per-window link. The chance that \uOccCarriersMid{}
carriers leave a window of \uOccContentLongMs{}~ms without a link is at most
\uCorMissA{} at $c=\uCorShareA$, \uCorMissB{} at $c=\uCorShareB$ and
\uCorMissC{} at $c=\uCorShareTol$. These bounds, and the links of at least
\uCorLinkMidTol{} and \uCorLinkManyTol{} in Section~\ref{sec:enforcement}, lie
two Monte Carlo standard errors on the conservative side of the estimate in
every regime. The shorter window is more sensitive: within
\uOccContentShortMs{}~ms the link falls to about \uCorLinkShortTol{} at
$c=\uCorShareTol$, so P's per-window condition is met at the time scale of a
percept rather than of its fastest components.

The window is also swept on its own, from one time step to \uWinLongestMs{}~ms,
for independent carriers. The chance that one carrier occupies a passing state
at some step of a window is propagated once on the same chain, so every window
comes from one pass, and the link of $K$ carriers within it is
$1-(1-h)^K$. The link reaches one half in every regime and at every noise share
from \uWinLowManyMs{}~ms with \uOccCarriersMany{} carriers and from
\uWinLowMidMs{}~ms with \uOccCarriersMid{}, and since $h$ grows with the
window it stays above one half at every longer one. Halving the grid spacing and
the time step moves both ends earlier, so these are the conservative values.

The switching chip is counted in closed form. On the rising half of a
transition the node's voltage crosses its threshold at a slew $\dot V$, a change
$\Delta V$ moves the crossing by $\Delta V/\dot V$ and the node's noise jitters
it by $\sigma/\dot V$, so the response is $2\Phi(\Delta V/2\sigma)-1$ whatever
the slew. Every admissible change of at least one noise amplitude then reaches
the fluctuation, exactly at one amplitude, so the node passes at the
fluctuation and at no higher yardstick. A node that switches in a fraction
$\alpha$ of the cycles of a clock of frequency $f$, with transitions of
duration $t$, spends $\alpha f t/2$ of its time on the rising half of one, and a
window of $N$ cycles holds no transition with probability $(1-\alpha)^N$. A
synchronizer with aperture $T_W$, clock $f_C$ and data changing at rate $f_D$
samples inside its aperture at the rate $T_W f_C f_D$, so at most a share $T_W
f_D$ of its samples do. Each sample is read as one bit, so it passes at no
yardstick above $\Phi(1)-1/2$, and at lower yardsticks that share bounds its
passing fraction. A second stage allowed a time $S$ to resolve fails
on average once every $e^{S/\tau}/(T_W f_C f_D)$ seconds, with $\tau$ the stage's
resolution time constant \citep{ginosar2011}; the declared values are that
tutorial's 28~nm example, $\tau=\uSwTauPs$~ps and $f_D=\uSwDataMHz$~MHz, with
$S$ one cycle.

The one place a working chip latches a transition is a synchronizer between
clock domains. With a \uSwAperturePs{}~ps aperture and data changing at
\uSwDataMHz{}~MHz \citep{ginosar2011}, its first stage samples inside the
aperture at most \uSwSyncPassPercent\% of the time, $\uSwSyncEventsLong$ times
in a window of \uOccContentLongMs{}~ms, and which way it resolves moves with the
timing of the transition; a second stage given one cycle to settle leaves it
unresolved once in more than $10^{\uSwMtbfOrders}$ years. What that second
stage takes is the bit the first resolves to. The noise in what the first stage
samples includes the transition's own jitter, one amplitude of the change, and
it is thermal, so Gaussian, and one bit under Gaussian noise does not reach the
fluctuation: at the centre of the aperture, where its two-sided response is
largest, a change of one noise amplitude in the transition's timing moves the
probability of either resolution by at most $\Phi(1)-1/2=\uYardBinaryCeiling$,
and the stage's own noise only lowers that. The synchronizer therefore fails
graded dependence at every sample, those inside its aperture included,
whichever protocol carries the data across the boundary, and so does a random
source that reads its bits from how a metastable stage resolves.

The ceiling depends on the noise law only through its mass near the centre.
A bit read as 1 when a quantity plus noise exceeds a threshold responds to a
change $a$ by the noise law's mass on one of the two intervals of width $a$ that
meet at the threshold, so its two-sided response is the smaller of the two, at
most half the mass of an interval of width $2a$. For a symmetric law with one
peak the smaller mass is largest with the threshold at the state, where it is
the mass between the centre and one amplitude. One bit therefore stays below
the fluctuation at every threshold exactly when the law puts less than twice the
fluctuation of its mass within one amplitude of its centre. Scaled to unit
standard deviation, Gaussian, logistic and Laplace noise meet this, and a
Student law with three degrees of freedom does not.

Several bits held near their thresholds together can read one graded quantity
$q$, as the stages of a time-to-digital converter read one transition time.
The word is a function of $q$ plus the quantity's own noise and the stages'
noise, and the stages' noise is independent of $q$. The response of the word
to a change of $q$ is therefore at most the response of $q$ itself,
$2\Phi(a/2\sigma)-1$ under Gaussian noise of amplitude $\sigma$, by the
data-processing inequality for total variation. With two thresholds half an
amplitude on either side of the state and no stage noise, the word's three
outcomes split the line where the two laws cross, and a change of one amplitude
in either direction moves it by exactly the fluctuation. A word whose
thresholds straddle the quantity within its noise thus passes exactly where the
quantity passes.

\paragraph{Scope of the estimates.} The single-input estimate combines in vitro
measurements of one connection type and one noise recording, through a linear
threshold crossing. The occupancy computation models one integrate-and-fire
membrane under white noise, with a threshold without dynamics of its own, and
its time constants, rates, windows, noise shares and carrier counts are declared
ranges, not fits. The recorded check covers one area of one species in one
dataset without simultaneous recordings, and reads its passing states off a
Gaussian model held at the slow part of the potential, which predicts
\uRecRateRatioMed{} times the median cell's firing rate. Correlation is one shared component at declared shares,
which span the correlations of neighbouring cells measured in one area of the
mouse, and the model shares the approach to threshold in the same proportion,
where the recordings show it to be mostly private \citep{poulet2008}. The
carrier counts stay far below the anatomical ones. The per-window bound is
proved for independent carriers and, without independence, as the variance of
the number that pass over the square of its mean, a ratio that correlation keeps
above a floor. The sweep of the window's length assumes independent carriers,
and shared input lowers the link most in the shortest windows. The relay cell
is a reduced model with no reticular feedback. The passing-state estimates
measure candidate sensitivity, not reciprocal contraction of a network's
decoded contents. The time windows are declared perceptual scales; the
temporal-order threshold supplies a benchmark rather than a universal lower
bound on content change.

\section{Digital hardware in detail}
\label{app:digital}

\paragraph{Clockless logic.} Asynchronous circuits have no clock. In a
quasi-delay-insensitive design, each stage signals completion to the next
through a handshake, and correctness holds under every assignment of gate and
wire delays apart from a few forks assumed isochronic \citep{martin2006}. Their
transition times vary gradedly with every voltage, as a spike time does. But
the design makes the computed values independent of those times: a value is
accepted once its code is complete, whatever delays produced it. The timing of
such a circuit is therefore a trace in the sense of Section~\ref{sec:cover}. It
moves with the physics, while the circuit's own contents are read from completed
codes, each held at a rail by restoring gates, so they meet the margin lemma as
a clocked circuit's contents do.

\paragraph{Leakage.} Real digital hardware leaks: supply noise, crosstalk and
temperature move the analog quantities behind every bit. The margin lemma says
where such leakage can reach content. If a content read as a word of
thresholded continuous quantities depends gradedly on any region in the exact
sense, some bit of the next readout sits on its threshold. Correct sampled
operation places those readouts inside margins. Gate restoration stabilizes
the rails, and the network of gates supplies logical coordination. The
constitutive graph tests whether an admissible physical change inside those
margins reaches another content above the yardstick.

The margin also has a width. If every bit of the next state is at least
$\delta$ from its threshold, each bit is read from an $L_v$-Lipschitz quantity
and the micro dynamics is $L$-Lipschitz, then a change to one region smaller
than $\delta/(L L_v)$ changes no bit. Leakage below that scale reaches content
only through the margin exception probability (Section~\ref{sec:enforcement}).
Above that scale the bound ceases to certify invariance; a sufficiently large
disturbance can cause a logical error. Digital design keeps ordinary noise
well below that scale: a textbook inverter's static noise margin is
\ueMarginPercent{}\% of its supply voltage, against an expected supply
variation of \ueSupplyPercent{}\% \citep{rabaey2003}, so the expected variation
is \ueNoiseToMargin{} of the margin. The nondeterminism of floating-point
reduction order is a choice among logical trajectories and lies outside both
results: it changes which content is computed, not how content depends on
graded state.

\paragraph{The margin's width.} A reliable rail and a near-threshold converter
obey different response laws, even on one chip. Adding bits refines the number
represented without narrowing any rail's voltage margin. By the noisy margin
theorem, reaching the fluctuation with an admissible change inside $r/L$
requires a margin exception probability at least that large. Since that
probability counts near approaches to thresholds, it is a different quantity
from the processor's logical error rate, and the criterion is applied to each
physical readout over its actual input range. The examples compare rails \ueMarginToNoise{} noise amplitudes
from threshold with model membranes averaging \uOccDistanceMin{} to
\uOccDistanceMax{} amplitudes below it.

A converter driven by an external graded signal is judged with that signal's
noise and its reader's integration time, and a word of bits or repeated
measurements may carry a graded response at that scale. For a hybrid system
the question is which such carriers overlap, and whether their responses and
restoration meet P in every content window.

\paragraph{Scope of the hardware examples.} The margin exception probability
counts near approaches as well as errors, so it is generally larger than a
logical error rate. The single-bit ceiling holds for the stated symmetric
single-peaked noise laws; a Student law with three degrees of freedom can break
it. A word of bits read jointly, or a sequence integrated over time, needs its
own response law. The thermal and switching examples declare their capacitance,
clock, activity, transition time and synchronizer.

\section{The bridge in detail}
\label{app:bridge}

\paragraph{Instantaneous design estimates.} For an additive Gaussian channel,
at unit gain, an input shift of one source noise amplitude reaches the
fluctuation when the effective channel noise is at most that amplitude.
These quantities are evaluated at the chosen input and output coordinates,
after filtering. A scalar quantizer suppresses a change at states sufficiently
far from an edge. With the declared noise, being farther than the source's
noise plus \ueEdgeQuantile{} times the recording noise suffices for one
admissible perturbation to miss the yardstick.

Under the information-matching approximation in the estimate, matching by
adding noise to the analog channel would require noise of standard deviation
\ueMatchedNoiseToStep{} times the quantizer's step.
Keeping that channel sensitive then caps the step at
\ueNoiseMatchMaxStep{} source noise amplitudes. Under uniform occupancy within
a step, the resulting fraction of states certified to fail is at most
\ueNoiseMatchFailPercent\%. Lowering bandwidth instead preserves this
instantaneous noise budget while changing the time course. The reported step
of \ueBridgeStepToNoise{} noise amplitudes, with the declared recording noise,
gives a certified failing fraction of at least \ueBandMatchFailPercent\% under
the same occupancy assumption.

A first-order filter of cutoff $f_c$ has time constant $1/(2\pi f_c)$.
The design floor of \ueBridgeMinCutoffHz{}~Hz compares this constant with the
restoration deadline in Appendix~\ref{app:window}. The preparation also measures
total delay and the closed loop's recovery of disagreement. The filter floor
is a preliminary constraint; meeting the deadline is a property of the whole
loop. Settings are fixed once the information controls are met and each arm's
temporal classification is established, and before any outcome is compared.

\paragraph{The complete reader and the content window.}
For a micro state $x$, let $C_j^{\rm next}$ be the next content actually taken
from carrier $j$, including any integration of several samples by its reader.
Let $\mathcal A_i(x)$ contain the admissible changes of source carrier $i$,
between its noise and its threshold, with other coordinates fixed. Write
\[
 r_{ij}(x)=\inf_{s\in\mathcal A_i(x)}
 \operatorname{TV}\!\left(
   \mathcal L(C_j^{\rm next}\mid x_i\leftarrow s,x_{-i}),
   \mathcal L(C_j^{\rm next}\mid x)\right).
\]
The laws are interventional, using the same declared noise process in each
case. An empty $\mathcal A_i(x)$ is excluded from certification. For a
trajectory $X$ and a content window $T$, define
\[
 G_{ab}(X,T)=
 \mathbf 1\!\left\{\exists t\in T,\ i\in a,\ j\in b:
       r_{ij}(X_t)\geq\theta\right\},
 \qquad \theta=2\Phi(1/2)-1.
\]
This expresses the carrier and window criterion used in
Section~\ref{sec:enforcement}. Both directions are evaluated, and the
probability that both occur in the same window is estimated with their
dependence retained. Restoring dynamics and its deadline are checked by a
separate perturbation of overlap discrepancy.

The order of quantifiers matters. The instantaneous failing fraction measures
time spent outside the passing set, whereas $G_{ab}$ records whether the set is
visited at all, and a brief approach to threshold is enough to set it to one. Several thresholds
reading the same graded input can also preserve information that a single bit
loses, as the example in Appendix~\ref{app:occupancy} shows. A reader that
integrates successive symbols is assessed on that joint sequence: repeated
noisy observations can resolve an input change that a single observation
misses. Filter memory, timing of code changes, recording noise correlations
and downstream membrane integration belong in this next-readout law.

To exclude a route by the noisy margin theorem, apply it to the full map from
the perturbed state to this next readout. Its Lipschitz constant and exception
probability cover the whole map and all relevant samples, and an admissible
change must remain inside its effective margin. A single-sample margin bound
provides that certificate only when the next readout uses that sample alone.
To establish a passing route, lower confidence bounds must cover every
admissible change for a selected carrier pair; a finite grid needs justified
monotonicity or regularity between its points. To establish failure, an upper
bound below the yardstick for one admissible change suffices for each candidate
pair, at every state the window visits. The observation window, intervention duration and tolerances are fixed
before outcome comparisons. The preparation measures alternative anatomical
routes as part of the same audit.

\paragraph{A specified dynamical alternative.}
Let $z_t$ contain the recurrent observer's estimates of the locations carried
by the two regions. At the chosen sampling interval its pilot-fitted update is
\[
 z_{t+1}=A z_t+B u_{t-d}+K\ell_t+\xi_t ,
\]
where $\ell_t$ is local sensory evidence, $u_t$ is the delivered bridge signal,
$d$ is its measured delay, and $\xi_t$ has the calibrated residual law.
The recorded input passes through the measured filters and, in the quantized
arm, the quantizer before entering $u_t$. Parameters describing the cortical
observer are shared across arms; the measured circuit transformation changes
with bandwidth and resolution. The state includes filter and delay memory.

For the matching task let $m_t=w^\top z_t$ be the predicted difference of the
two location estimates. If the decision is \emph{same} when $|m_t+e_t|\leq r$,
the model's choice probability is
\[
 p_{\rm same}(t)=F_e(r-m_t)-F_e(-r-m_t),
\]
with $F_e$ the pilot-fitted continuous cumulative distribution of decision
noise and a fixed criterion $r$. For unity reports the specified alternative is
\[
 \operatorname{logit} p_U(t)
   =\gamma_0+\gamma_D|m_t|+\gamma_V v_t+\gamma_q q_t ,
\]
where $v_t$ is the observer's uncertainty about the location difference and
$q_t$ is the independently measured local visibility score. The coefficients
are fitted on calibration blocks and fixed for the comparison. Both decision
models use a common rule across arms, with no free coefficient for the analog
or quantized label.

\paragraph{Calibrating the report readout.} Before the human bridge comparison,
the same subject performs a separate calibration with the natural connection
intact. The two fields carry distinguishable features, presented together on
some trials and in deliberate alternation at several dwell times on others.
Where an ambiguous display elicits reported perceptual switches, it provides a
further timing control: alternation of the stimuli is not assumed to equal
alternation of experience. A cue at an unpredictable time asks whether the
features were present in one simultaneous scene at that instant, appeared in
succession, or only one was present; ``uncertain'' is an available answer.
Other trials probe each feature separately, to measure local visibility and
report ability without requiring a judgment of unity. Report category, latency
and confidence are recorded, with continuous switch reports in designated
calibration blocks. Eye position and intracranial activity constrain the timing
and local availability of the features. A decoder trained on local-feature
trials is held fixed across conditions; concurrent neural decoding is not
itself a measure of experienced unity. An optional functional MRI localizer can
be collected in a separate session; the bridge comparison uses the intracranial
recordings and reports from the same trials.

The report analysis compares two fitted accounts. A joint-state account permits
both features in one candidate perceptual state. A switching account has states
in which one field or the other is current, with fitted dwell times, memory and
report integration; it can therefore predict an answer of ``one scene'' even
after a succession of separate states. Both accounts take the observer's
estimated feature states as input and share measured local visibility, task
evidence, report delays and decision biases. The logistic $p_U$ above is the
observer's marginal prediction for the unity answer; the report models extend
it to the distribution of report category, latency, confidence and local-probe
answers. Calibration fits those distributions and scores both accounts on
held-out trials. The report criterion, temporal range, minimum held-out
separation between their predicted distributions and equivalence margins for
local visibility and report ability are fixed from pilot data before bridge
outcomes are examined. Fitted report parameters are then frozen; the measured
bridge signals may change the models' inputs but the arm label adds no free
report parameter.

The human comparison is informative about R only in blocks where the calibrated
models make separable report predictions, both fields remain locally available,
and the physical test classifies the bridge routes. The primary report contrast
is the probability of a simultaneous-scene answer after the unpredictable cue,
with local-feature detection and report ability matched across arms. Latency,
confidence and switch reports test the switching account on held-out blocks. The
recurrent observer is scored against the full report distribution, not just the
fraction of simultaneous answers. If switching is faster than the calibrated
report and neural resolution, or if the two fitted accounts make equivalent
predictions, these observations do not distinguish switching from unity. The
calibration tests the usefulness of R at the measured time scale; it does not
turn reports or coactive neural signals into direct observations of experience.

The factorial comparison fits the effects of bandwidth and quantization
separately, while the resolution sweep at fixed bandwidth tests their
interaction with noise and delay. The experiment records impulse responses,
output spectra, stimulation gain and discrepancy recovery as well as transfer
entropy and task information. Predictions concern the complete response and
recovery distributions on held-out blocks. This alternative can predict an
analog advantage from smoothing or a quantized advantage from transmitted
signal strength. P with R additionally rules out preserved unity reports in a
condition certified to fail its coupling requirement. A condition that both
accounts predict alike measures their common mechanism; a disagreement
between their predictions defines the decisive comparison.

\paragraph{Whether the loops can be matched.} The saved simulations assess information matching for transmission from
region A to region B, at a 1~ms step and in units of A's noise amplitude.
The proposed preparation uses reciprocal loops and adds the temporal
certification and observer comparison above. A task variable, a process of
standard deviation \uBrTaskSdLow{} to \uBrTaskSdHigh{} and time constant
\uBrTaskTauShort{} or \uBrTaskTauLong{}~ms, drives region A on top of A's own
noise. A is recorded with noise of its own amplitude and passed through the
shared filter, then through the analog loop's cutoff or the quantizer, and the
shared output stage drives region B, a leaky integrator with noise of its own.
Both quantities are estimated twice. The linear estimator takes transfer
entropy from A's recording to B's by the linear-Gaussian formula, and task
decodability as the variance of the task variable that a linear decoder of B's
recording explains on held-out trials. It misses what the quantizer's
nonlinearity passes on, so the nearest-neighbour estimator takes transfer
entropy as a conditional mutual information \citep{kraskov2004,frenzel2007} and
decodability as the variance a decoder would explain if the task information
in B's recording, estimated the same way, were Gaussian; on the analog loop the
two estimators agree. For each step and estimator, two cutoffs are read off a
grid from the floor above to 1~kHz: the one that matches the quantized loop's
transfer entropy and the one that matches its decodability. Both measures rise
with the cutoff, so at the lower of the two the analog loop carries no more of
either.

At the step of \ueBridgeStepToNoise{} noise amplitudes, in every regime whose task
variable spans at least half a step, the linear transfer entropy is matched
between \uBrCutoffMin{} and \uBrCutoffMax{}~Hz, well above the floor, and the
matched analog loop explains \uBrGapMin{} to \uBrGapMax{} less of the task
variable's variance than the quantized loop. The same holds at every simulated
step no larger than twice the task variable's standard deviation. Lowering the
bandwidth removes fast activity that carries transfer entropy and little of the
task, while the quantizer removes small changes at every frequency, so at
matched linear transfer entropy the quantized loop keeps more of the task. When
the task variable spans only a fifth of a step, the matched analog loop can
carry more task information, by up to \uBrGapOtherMax{}, and the step has to be
made finer before the loops are compared. The task is therefore chosen so that
its variable spans several noise amplitudes of the recorded region.

By the nearest-neighbour estimator the quantized loop carries more transfer
entropy than the analog loop does at any cutoff up to 1~kHz, because its jumps
tell the driven region when the recorded one crossed a step, so at the declared
step no cutoff matches it. At the steps where one does, the matched analog loop
carries more task information in \uBrNnGapPositive{} of \uBrNnGapCases{} cases,
by up to \uBrNnGapMax{}: which side of a transfer-entropy match the task
information falls on depends on the estimator. The lower match does not. The
nearest-neighbour decodability is matched between \uBrNnCutoffMin{} and
\uBrNnCutoffMax{}~Hz, above the linear transfer-entropy match in every regime,
so the lower match is the linear one, and a preparation sets the cutoff there.
At that cutoff, by the nearest-neighbour estimator, the analog loop carries
\uBrCommonTeMinPercent{} to \uBrCommonTeMaxPercent\% less transfer entropy and
explains \uBrCommonGapMin{} to \uBrCommonGapMax{} less of the task variable's
variance than the quantized loop, and it carries less of both at every simulated
step no larger than twice the task variable's standard deviation.

On the preparation, the decoder is fitted on other blocks of the same loop, the
step and the cutoff are set together on pilot blocks, and the check is repeated
on the blocks that are compared.

\paragraph{Certifying failure over a window.} Criterion $G$ passes a loop whose
quantizer input visits a passing state anywhere in a content window, and a
continuous task variable crosses the quantizer's edges as it moves. At the
declared step, in every simulated regime whose task variable spans half a step,
the quantized loop's input came within the passing distance of an edge in
\uBrOuVisitMinPercent\% of the simulated \ueContentMs{}~ms windows. With such a task
both loops pass P, and the decisive blocks do not arise. The task therefore
presents one stimulus per trial, held for the trial, whose represented value
lies within \uBrHeldSpread{} noise amplitudes of the centre of a step. With
\uBrHeldStimuliFew{} or \uBrHeldStimuliMany{} such stimuli, the simulated input
visited the passing band in at most \uBrHeldVisitMaxPercent\% of windows, and
the quantized loop is certified to fail in the rest. A change of stimulus
crosses an edge, so the window is the period in which the content is held,
after the loop has settled at the new level: in simulation it opens
\uBrHeldSettleTaus{} time constants of the slowest analog filter after the
stimulus. Held stimuli also give a
comparison within the quantized arm. The loop records its own input, so its
trials divide into those whose input visited the passing band and those whose
input stayed clear of it, and P with R predicts that the second lose the
calibrated unity readout more often than the first. A visit also marks a
larger excursion of noise, so the recurrent observer is scored on the same
division.

With held stimuli both loops deliver the stimulus almost completely: a linear
decoder of B's recording explains at least \uBrHeldDecodMin{} of its variance,
for the quantized loop and for the analog loop at its slowest cutoff,
\ueBridgeMinCutoffHz{}~Hz. Most of the transfer entropy then comes from the
held level, and at that cutoff the analog loop carries \uBrHeldFloorTeMinPercent{}
to \uBrHeldFloorTeMaxPercent\% of the quantized loop's linear transfer entropy,
so lowering its bandwidth cannot match the pair. The analog loop therefore adds
white noise of its own before its cutoff filter. The filter passes little of
that noise to the delivered current, where the loop still passes while its
noise stays within one noise amplitude of the region, as in the instantaneous
estimate above. The pilot blocks set the noise at which the analog loop carries
\uBrNoiseMarginPercent\% less linear transfer entropy than the quantized loop
and no more task information. In simulation that noise is \uBrHeldNoise{} noise
amplitudes, and the loop's noise at the delivered current, filtered recording
noise included, is \uBrHeldChannelNoise{} amplitudes. On \uBrNoiseBlocks{} further blocks
of \uBrBlockTrials{} trials, the analog loop then carries at most
\uBrHeldNoiseTeMaxPercent\% of the quantized loop's linear transfer entropy in
every held regime, and no more task information. At these rates the
nearest-neighbour estimate of transfer entropy is dominated by its bias, so the
linear estimate sets this match.

With blocks of \uBrBlockTrials{} trials repeated on independent noise, the matched transfer
entropy and the gap vary from block to block, and their confidence intervals
narrow with the square root of the trials. The behavioural comparison, accuracy
\uBrAccHigh{} against \uBrAccLow{} at a two-sided level of 0.05 and power 0.8,
needs \uBrTrialsBehaviour{} trials per loop, and the neural comparison, at a
standardized difference of \uBrNeuralEffect{}, needs \uBrTrialsNeural{}. At the
behavioural count, by either estimator, the model's transfer entropies are
estimated to within \uBrTeTolPercent\% and the difference in task variance to within
\uBrGapTol{}, smaller than every margin above in these simulations. Those counts describe
the declared pairwise effects. Pilot data determine the repeated-block
variance, multiple-comparison plan and equivalence power for the factorial
experiment and report readout. The limits of this transmission model are
collected in Section~\ref{sec:limitations}.

The analog arm is kept analog end to end so that quantization is an explicit
experimental factor. Each arm's status under P is determined by the complete
response protocol above.

\paragraph{Stimulation artefact.} Event-triggered loops blank the recording
around each pulse, and a continuous drive leaves no interval to blank. The loops
therefore record and stimulate in separate frequency bands. Each loop reads
multi-unit activity, above a few hundred hertz, takes its envelope, and drives
the other region with a current that follows the envelope and so lies in the
band below it. Rectifying and smoothing are analog operations, so the analog
loop stays analog end to end. What leaks across the bands is removed by
subtracting the loop's own output, which the loop knows exactly, passed through
the transfer from stimulator to recording contact measured on open-loop
calibration blocks. Both loops end in the same output stage, which smooths the
quantizer's steps into the stimulation band, and share the stimulator, the
bands and the subtraction, so both arms use the same artefact path. Their different waveforms can still
produce different residuals. Open-loop blocks in which each stimulator follows
activity recorded in another block estimate that residual separately in every
bandwidth and quantization condition. Its uncertainty is propagated to the
response bounds and the outcome comparison.

\paragraph{Writing a location across a population.} A location is carried by a
population whose units have receptive fields, and one current cannot write it.
The bridge therefore runs one loop per channel: each recording channel in A is
paired with the stimulating channel in B whose units share its receptive field,
so the delivered pattern is topographic, and each quantized channel has its own
quantizer. Simultaneous stimulation through many electrodes in visual cortex
already produces percepts of shapes, motion and letters matched to the
electrodes' receptive fields \citep{chen2020}. Microstimulation activates a
sparse and distributed set of neurons, partly through their axons, rather than
a dense volume around the tip \citep{histed2009}, so the transfer from each
stimulating channel to B's population is measured on open-loop blocks, and the
task variable is the one decoded from the activity each loop evokes in B.
Both arms share the channel map, the stimulator and that transfer. The
simulations above model one channel.

\paragraph{Interrupting the connection.} The natural route is interrupted at
its terminals. Projection neurons in A express an inhibitory designer receptor
targeted to their axons, and its ligand, delivered locally in B, suppresses
their release there, reversibly and only on that pathway \citep{stachniak2014}.
Optogenetic inhibition at terminals attenuates evoked release when timed
precisely, while sustained archaerhodopsin activation increases spontaneous
release \citep{mahn2016}, so it suits only brief blocks. Indirect routes, through
the pulvinar or other cortical areas, remain, so the natural route is reduced
rather than severed. The directed perturbations measure how much of a nudge in A
still reaches B with both loops off, and that residual enters the certification
as a biological path of its own. It is measured before and after every block,
because it can grow: behaviour impaired by acute silencing of an area recovers
spontaneously within days of a permanent lesion of the same area
\citep{otchy2015}, and a pathway silenced for weeks invites the same
compensation. A ceiling on the residual, fixed before any comparison, is the
largest residual at which the quantized loop's complete map to B, residual path
included, still fails criterion $G$; a block in which the ceiling is crossed
leaves the quantized arm uncertified.

\paragraph{A preparation that changes over weeks.} A bridge experiment runs for
weeks, and the substrate it tests changes with it. Unbridged blocks interleaved
with bridged ones in every session give a same-day baseline, so recovery
through other routes is subtracted session by session rather than once per
animal. The bridge is itself a plasticity protocol: the spike-triggered implant
cited as precedent reorganized motor cortex output over days, with changes
lasting more than a week \citep{jackson2006}, and the two arms deliver different
waveforms and may induce different changes. The recommended design
counterbalances the order of the arms across animals and runs the fewest
sessions the power analysis allows. Acute preparations remove both processes at
a cost in trials per animal, and are the alternative for a first arm; the
choice rests on pilot variance and belongs to the experiment.

\paragraph{Learned stimulation codes.} A stable stimulation pattern can be
learned as a symbol: monkeys learn to discriminate objects signalled only by
temporal patterns of intracortical microstimulation \citep{odoherty2011}. A
quantized loop whose levels stay fixed for weeks could restore behavioural
integration through a learned code rather than through coupling, and that
would read as a preserved readout in a condition certified to fail P. Two
signatures separate the routes. A readout restored by coupling is present from
the first bridged blocks, while one restored by a learned code improves over
sessions, so the readout is reported session by session as well as pooled. And
a learned code is tied to the levels it was learned on. The recommended control
relabels the loop between sessions: the held stimuli and the quantizer's levels
shift together by a fraction of a step, a half step in the simulations, in both
arms. Every stage of the model loop other than the quantizer is linear and
time-invariant, and the quantizer commutes with the joint shift, so every
signal moves by a constant. In simulation the quantized loop's transfer entropy
and task information, by both estimators, and its visits to the passing band
are unchanged, and every level it delivers is one the unshifted sessions never
delivered. The stimuli stay at the centres of steps, so the certification
stands. A readout that rests on how B's own dynamics read the delivered current
follows the shift, since A's stimulus and B's current move together; a code
learned on the earlier sessions' levels does not. A learned code that interpolates between
levels can survive the shift, and the time course is what catches it. Permuting
the levels instead breaks every learned map, and also breaks the topographic
correspondence through which B reads the current, so a readout lost under
permutation does not tell the two routes apart. Which relabelling a preparation
uses, and how often, is a choice for the experiment.

\paragraph{Size of the experiment.} The trial counts above are per loop
condition. They multiply with the cells of the factorial design and the blocks
of the resolution sweep, and they grow with the equivalence margins that
preserved reports need. The number of cells is therefore fixed from pilot
variance, before any comparison, and a first experiment can run the
information-controlled pair and its unbridged control before the full
factorial.

\paragraph{Scope of the simulations.} The saved simulations show that information
can be controlled in a one-directional transmission model with declared noise
and filters. They do not establish that the full reciprocal preparation falls
on opposite sides of P, and they do not fit the rival observer. The model has
no spikes, stimulation artefact or plasticity. Over the weeks an experiment
runs, indirect routes can strengthen and the bridge can reorganize the
connections it drives; the design measures the residual route in every block
and bounds it in advance, and does not model either process. Relabelling
leaves the information a loop carries unchanged exactly in the linear model
only, and on a preparation it is measured on the relabelled blocks. The fraction of time a loop
fails at an instant does not certify that it fails over a whole window, and
bounds on single bits do not certify a reader of a joint word or of repeated
samples. Temporal response, alternative anatomical routes and restoration need
measuring. The factorial comparison and resolution sweep are proposals, with
power and equivalence margins to be set on pilot data.

\section{Timing the field's cone}
\label{app:field}

Brain tissue carries an electric field as
well as synapses. At the frequencies of neural activity that field is
quasi-static \citep{gratiy2017}: it reaches every point of the tissue it spans
with a propagation delay negligible on the neural time scales considered here. Synaptic influence between distant regions, by
contrast, arrives only after axonal conduction and synaptic transmission, no
sooner than \ueConeMaxMs{}~ms across the longest cortico-cortical fibres. If two
regions re-agree after a local perturbation faster than the synaptic route
allows, the coupling has a non-synaptic part, and the timing measures the reach
of the kernel tail of Section~\ref{sec:reach} directly.

The field's strength sets the distance at which the test of the field's causal
cone in Section~\ref{sec:tests} can decide anything.
Endogenous fields in cortex peak near \ueFieldPeak{}~mV/mm in vivo
\citep{frohlich2010}, networks of neurons detect fields from
\ueFieldDetection{}~mV/mm \citep{francis2003}, and the potential of a local
cortical source decays as $r^{-2.1}$ across millimetres \citep{rebollo2021}.
With the peak placed at the nearest distance of that measurement, the field of a
local source falls to the detection threshold within \ueFieldReachMm{}~mm, and
misses it by \ueFieldDeficitOrders{} orders of magnitude at \ueFibreCm{}~cm and
by \ueFieldDeficitLocalOrders{} at \ueLocalCm{}~cm.
The field's cone is therefore tested at millimetre distances, where activity
has been observed to synchronize across a cut through cortex by the field alone
\citep{rebollo2021}. At centimetre distances P predicts that re-agreement
arrives through synaptic coupling, which is graded as well.

The timing can be measured with intracortical recording, with care. The
stimulation artefact saturates clinical amplifiers during the first
milliseconds, masking the earliest monosynaptic responses \citep{keller2014},
and early responses at distant contacts carry a volume-conducted component that
scales with distance as the artefact does \citep{prime2020}. Three measures
separate active re-agreement from the passive field that carries the stimulus:
template subtraction of the artefact \citep{trebaul2016}; multi-unit activity or
current-source density at the distant site, which the passive spread of the
local field potential does not reach \citep{kajikawa2011}; and a deadline set
for each subject from the tractography length of the connecting fibres
\citep{caminiti2013}.

\paragraph{Scope.} A long-range tail improves agreement only in proportion
to its conductance against the short-range part. The field's reach rests on an
estimate that places its peak at a declared distance, and its contribution
across centimetres is a quantity to be measured.

\section{Further related work}
\label{app:related}

\paragraph{Embodied architectures.} \citet{starzyk2026} propose that candidate
conditions for consciousness involve sensory representations integrated with
regulation, affect and recurrent feedback in the Motivated Emotional Mind
(MEM) architecture, and leave realization in artificial substrates as a
hypothesis to be tested through causal organization and temporal dynamics. P
gives one part of that question, the coupling of contents, a mechanistic
criterion: whether their carriers respond gradedly above noise and restore
agreement within a content window, measured by the same intervention on any
substrate. MEM's call for comparisons with competing architectures and hybrids
is the kind of explicit model comparison the bridge builds in.

\paragraph{Biology and the medium.} \citet{seth2026} argues that consciousness
may depend on biological properties that computation does not capture. P makes
one such property explicit, and measurable: sensitivity above noise and
restoration within a window, assessed by one protocol on membranes and logic
nodes. It locates that property in how the substrate is organised, and admits
non-biological hardware that has it (Section~\ref{sec:ai}). Mortal computation,
whose parameters are useful only on the hardware instance that learned them
\citep{hinton2022,ororbia2023}, shares P's refusal to separate the computation
from the medium.

The distinction also concerns where a learning signal is available. Under the
noisy-margin hypotheses a content read from bits has a response no larger than
its margin exception probability (Section~\ref{sec:enforcement};
Appendix~\ref{app:formal}); a graded substrate can carry a local
response to a weak nudge as it relaxes. Weak nudges followed by relaxation are
also used in equilibrium propagation \citep{scellier2017}, while physical
networks can be trained with a hybrid physical and digital backpropagation
procedure \citep{wright2022}. P supplies neither a learning rule nor an
advantage in learning or representation: digital hardware can retain smaller
changes by using more bits, and the reach bound in Section~\ref{sec:reach}
expresses consistency across a distributed content.

\paragraph{Analog and digital.} On the mechanistic account of
\citet{piccinini2008}, a digital computer manipulates strings of digits, states
its components distinguish reliably, and which class a system belongs to is
fixed by its mechanism. P's symbol, a content read through a noise margin, is
that reliability stated as a property of the readout, with the margin measured
in the parts' own noise; P then asks what the reliability costs, namely graded
dependence below the margin. \citet{maley2011} separates analog from continuous
and digital from discrete representation, and P's line follows the second
pair, not the first: a spike time is a physical content whether or not it
represents by analogy, and a continuous quantity latched through a margin is a
symbol. \citet{maudlin1989} argues that a computation's counterfactual
structure can be carried by machinery that is idle on the actual run, which
sits badly with consciousness supervening on present physical activity. P
states its counterfactual condition on present activity: graded dependence
asks how the actual carriers respond to changes of the actual state, above
their noise, and idle machinery responds to none.

\paragraph{Field theories.} The electromagnetic field theory of
\citet{mcfadden2020} identifies consciousness with the brain's field, supported
by evidence that endogenous fields entrain cortical activity
\citep{frohlich2010}. \citet{miller2026} place cognition and consciousness in
travelling waves that synaptic and ephaptic coupling sustain together, and take
consciousness to arise when those waves bring cortex into a globally integrated
state. Their analog computation is set apart from digital computation by
running in parallel. P treats the field, and the waves it carries, as ways
among several to realize graded coupling, and draws the line between analog
and digital at the noise margin, which a parallel digital machine keeps.

\section{Formal results}
\label{app:formal}

Table~\ref{tab:formal} lists the machine-checked results used here, from the
Lean~4 development in
the \href{https://github.com/bobaseb/coupling_gated_cortical_coherence}{project repository},
in its four \texttt{Phase10} modules. Table~\ref{tab:formal} maps each result to its
declaration and to the section that argues from it. Every theorem rests only on
Lean's foundational axioms \texttt{propext}, \texttt{Classical.\allowbreak{}choice} and
\texttt{Quot.sound}, which the build verifies for every declaration of the
development. Small concrete models in \texttt{Examples/} meet the hypotheses
of the bounds and show where they are attained. In this table, a system
means a component of the stipulated coupling graph. The digital exclusion rows
use the full noisy-margin hypotheses, including an admissible change above
noise within the effective margin for every source. Connectivity and the
probabilistic reach bounds concern sensitivity; contraction and the experiential
interpretation are distinct requirements. The observer equations in
Appendix~\ref{app:bridge} specify an experimental model.

{\small
\begin{longtable}{>{\raggedright\arraybackslash}p{0.47\textwidth}c>{\raggedright\arraybackslash}p{0.34\textwidth}}
\caption{The paper's formal results and the Lean declarations that carry them.}
\label{tab:formal} \\
\hline
Result & Section & Declaration \\
\hline
\endfirsthead
\hline
Result & Section & Declaration \\
\hline
\endhead
A readout with a margin, under continuous micro dynamics, has no graded dependence on any region & \ref{sec:enforcement} & \texttt{not\_\allowbreak{}physicallyEnforced\_\allowbreak{}of\_\allowbreak{}margin} \\
The same for any content read from a finite word of thresholded continuous quantities & \ref{sec:enforcement} & \texttt{not\_\allowbreak{}physicallyEnforced\_\allowbreak{}of\_\allowbreak{}bits} \\
A thresholded continuous quantity has a margin off its threshold & \ref{sec:enforcement} & \texttt{hasMargin\_\allowbreak{}threshold} \\
A category read from a carrier depends gradedly on a region only where the carrier does & \ref{sec:enforcement} & \texttt{GradedDependence.of\_\allowbreak{}comp} \\
Every function of a bit word, after steps that keep the bits off their thresholds, depends gradedly on no region & \ref{sec:enforcement} & \texttt{not\_\allowbreak{}gradedDependence\_\allowbreak{}iterate\_\allowbreak{}of\_\allowbreak{}bits} \\
Shells in series bound the effective conductance & \ref{app:reach} & \texttt{conductance\_\allowbreak{}le\_\allowbreak{}shell} \\
Crossing coupling at most $c\,(k+1)$ gives resistance at least $\log(n+1)/c$ & \ref{app:reach} & \texttt{conductance\_\allowbreak{}mul\_\allowbreak{}log\_\allowbreak{}le} \\
An averaging chain from $a$ to $b$ bounds the resistance by $2(\sum_k \rho_k)^2$ & \ref{app:reach} & \texttt{one\_\allowbreak{}le\_\allowbreak{}conductance\_\allowbreak{}of\_\allowbreak{}chain} \\
A tail $K(r)\gtrsim r^{-(2+\sigma)}$ with $\sigma<2$ bounds the conductance below at every distance & \ref{app:reach} & \texttt{le\_\allowbreak{}conductance\_\allowbreak{}of\_\allowbreak{}powerLaw} \\
Adding coupling never raises the effective resistance & \ref{app:reach} & \texttt{conductance\_\allowbreak{}mono} \\
A direct coupling caps the resistance at its reciprocal & \ref{app:reach} & \texttt{le\_\allowbreak{}conductance\_\allowbreak{}of\_\allowbreak{}edge} \\
A Lipschitz encoder carries mean-square phase agreement to content agreement & \ref{sec:reach} & \texttt{integral\_\allowbreak{}dist\_\allowbreak{}sq\_\allowbreak{}le} \\
A relative encoder reports one content at every site of a wave & \ref{app:reach} & \texttt{relContent\_\allowbreak{}eq\_\allowbreak{}of\_\allowbreak{}wave} \\
A relative encoder's discrepancy is bounded by the departure from a wave & \ref{app:reach} & \texttt{dist\_\allowbreak{}relContent\_\allowbreak{}le} \\
Tracking a remote variable requires it to lie in the causal past & \ref{sec:reach} & \texttt{mem\_\allowbreak{}ball\_\allowbreak{}of\_\allowbreak{}reconstructs} \\
Contraction by $\kappa$ reaches $\varepsilon$ by step $\log(d_0/\varepsilon)/\log(1/\kappa)$ & \ref{sec:reach} & \texttt{disc\_\allowbreak{}iterate\_\allowbreak{}le\_\allowbreak{}of\_\allowbreak{}log\_\allowbreak{}le} \\
A discrepancy shrinking by at most $\rho$ per step is above $\varepsilon$ before $\log(d_0/\varepsilon)/\log(1/\rho)$ & \ref{sec:reach} & \texttt{lt\_\allowbreak{}disc\_\allowbreak{}iterate\_\allowbreak{}of\_\allowbreak{}lt\_\allowbreak{}log} \\
Graded dependence of a bit word requires some bit exactly on its threshold & \ref{sec:ai} & \texttt{exists\_\allowbreak{}threshold\_\allowbreak{}of\_\allowbreak{}gradedDependence} \\
A one-region change below $\delta/(L L_v)$ changes no bit & \ref{sec:ai} & \texttt{bits\_\allowbreak{}eq\_\allowbreak{}of\_\allowbreak{}lipschitz} \\
Under noise, a one-region change below $r/L$ moves the probability of every event of the next content by at most the margin exception probability & \ref{sec:enforcement} & \texttt{law\_\allowbreak{}le\_\allowbreak{}of\_\allowbreak{}marginRate} \\
The same for anything computed from noisy bits, with margin exception probability the probability of landing within $\delta$ of a threshold & \ref{sec:enforcement} & \texttt{bits\_\allowbreak{}law\_\allowbreak{}le\_\allowbreak{}of\_\allowbreak{}lipschitz} \\
The response of a content to one region grows with the scale & \ref{sec:enforcement} & \texttt{response\_\allowbreak{}mono} \\
Below $r/L$ the response is at most the margin exception probability & \ref{sec:enforcement} & \texttt{response\_\allowbreak{}le\_\allowbreak{}of\_\allowbreak{}marginRate} \\
Below $r/L$ the finite-difference nudge signal is at most the margin exception probability divided by the nudge size & \ref{app:related} & \texttt{nudgeSignal\_\allowbreak{}le\_\allowbreak{}of\_\allowbreak{}marginRate} \\
For symmetric overlaps, graded dependence at every directed overlap holds exactly when every overlapping pair is directly coupled & \ref{sec:enforcement} & \texttt{enforcedAtNoiseFloor\_\allowbreak{}iff} \\
A region whose content has a margin with margin exception probability below the fluctuation is coupled to no region, and is one system only with itself & \ref{sec:enforcement} & \texttt{not\_\allowbreak{}coupledAtNoiseFloor\_\allowbreak{}of\_\allowbreak{}record}, \texttt{sameSystem\_\allowbreak{}iff\_\allowbreak{}eq\_\allowbreak{}of\_\allowbreak{}record} \\
For any set of such records, two regions are one system exactly when a chain of couplings avoiding every record joins them & \ref{sec:enforcement} & \texttt{sameSystem\_\allowbreak{}iff\_\allowbreak{}of\_\allowbreak{}records} \\
A content that depends on a region only through a record's symbol responds to it by at most the record's margin exception probability, so write-back through a record couples nothing & \ref{sec:enforcement} & \texttt{shiftResponse\_\allowbreak{}le\_\allowbreak{}of\_\allowbreak{}factors}, \texttt{not\_\allowbreak{}coupledAtNoiseFloor\_\allowbreak{}of\_\allowbreak{}factors} \\
A record that reads two graded regions joins neither, a write-back through it links neither, and a graded reader under linear dynamics with uniform noise joins two uncoupled regions & \ref{sec:enforcement} & \texttt{tally\_\allowbreak{}sameSystem\_\allowbreak{}iff}, \texttt{writeBack\_\allowbreak{}not\_\allowbreak{}coupled}, \texttt{reader\_\allowbreak{}sameSystem} \\
Asking graded dependence above the noise floor of every carrier implies asking it of some carriers of each region & \ref{sec:enforcement} & \texttt{EnforcedAtNoiseFloor.\allowbreak{}enforcedByCarriers} \\
A state at which some carriers of each region pass and not every carrier does & \ref{sec:enforcement} & \texttt{spare\_\allowbreak{}enforcedByCarriers}, \texttt{spare\_\allowbreak{}not\_\allowbreak{}enforcedAtNoiseFloor} \\
Regions joined by carriers at every overlap are one system & \ref{sec:enforcement} & \texttt{EnforcedByCarriers.\allowbreak{}regionSameSystem} \\
Bits with margin exception probability below the fluctuation: no carrier of any region reaches any other, and each region is a system of its own & \ref{sec:enforcement} & \texttt{not\_\allowbreak{}reachesAtNoiseFloor\_\allowbreak{}of\_\allowbreak{}bits}, \texttt{regionSameSystem\_\allowbreak{}iff\_\allowbreak{}eq\_\allowbreak{}of\_\allowbreak{}bits} \\
With $K$ independent candidate carriers each giving directed reach within a window with probability at least $p$, that direction fails with probability at most $(1-p)^K$ & \ref{sec:enforcement} & \texttt{measure\_\allowbreak{}not\_\allowbreak{}reachesWithin\_\allowbreak{}le} \\
Without independence, directed reach fails with probability at most the variance of the number of passing carriers over the square of its mean & \ref{sec:enforcement} & \texttt{measure\_\allowbreak{}not\_\allowbreak{}reachesWithin\_\allowbreak{}le\_\allowbreak{}variance} \\
Bits with margin exception probability below the fluctuation couple no pair of regions, so each region is a system of its own & \ref{sec:enforcement} & \texttt{sameSystem\_\allowbreak{}iff\_\allowbreak{}eq\_\allowbreak{}of\_\allowbreak{}bits} \\
The same bits fail graded dependence above the noise floor at any overlap of two regions & \ref{sec:enforcement} & \texttt{not\_\allowbreak{}enforcedAtNoiseFloor\_\allowbreak{}of\_\allowbreak{}bits} \\
A smaller shift of a Gaussian moves no event more than a larger one & \ref{sec:enforcement} & \texttt{gaussian\_\allowbreak{}shift\_\allowbreak{}le} \\
Where the response grows with the change, graded dependence above the noise floor is decided by a change of one noise amplitude & \ref{sec:enforcement} & \texttt{gradedAboveNoise\_\allowbreak{}iff\_\allowbreak{}of\_\allowbreak{}mono} \\
Under linear dynamics with Gaussian noise, the response grows with the change, and graded dependence and coupling are decided at one noise amplitude & \ref{sec:enforcement} & \texttt{gaussLin\_\allowbreak{}coupledAtNoiseFloor\_\allowbreak{}iff} \\
A shift of a density with a single peak moves no event more than a larger shift, in either direction & \ref{sec:enforcement} & \texttt{lawRise\_\allowbreak{}map\_\allowbreak{}add\_\allowbreak{}mono\_\allowbreak{}of\_\allowbreak{}unimodal} \\
Under linear dynamics with additive noise whose density has a single peak, graded dependence and coupling are decided at one noise amplitude & \ref{sec:enforcement} & \texttt{noisyLin\_\allowbreak{}coupledAtNoiseFloor\_\allowbreak{}iff} \\
Laws with a monotone likelihood ratio, exponential families among them, cross once & \ref{app:noise} & \texttt{singleCrossing\_\allowbreak{}of\_\allowbreak{}mlr}, \texttt{singleCrossing\_\allowbreak{}expFamily} \\
Where the next content's laws cross once along a parameter the region moves monotonically, graded dependence above the noise floor is decided by a change of one noise amplitude up and one down & \ref{app:noise} & \texttt{gradedAboveNoise\_\allowbreak{}iff\_\allowbreak{}of\_\allowbreak{}crossing} \\
\hline
\end{longtable}
}

\end{document}